\documentclass[sn-mathphys-num]{sn-jnl}

\usepackage{graphicx}
\graphicspath{{figures/}}
\usepackage{listings}
\usepackage{caption}
\usepackage{multirow}
\usepackage{booktabs}
\usepackage{amsthm}
\usepackage{xcolor}
\usepackage{subcaption}
\usepackage{placeins}
\usepackage{amsmath}
\usepackage{amsfonts}
\usepackage{amssymb}
\usepackage{hyperref}
\usepackage{url}

\definecolor{pendingred}{RGB}{192,0,0}

\usepackage{array}
\newtheorem{theorem}{Theorem}[section]
\newtheorem{lemma}[theorem]{Lemma}
\newtheorem{proposition}[theorem]{Proposition}
\newtheorem{corollary}[theorem]{Corollary}
\theoremstyle{definition}

\theoremstyle{remark}

\begin{document}

\title{NextHAM-V2: Accurate and Symmetry-Exact Hamiltonian
Learning for Quantum Responses across the Periodic Table}

\author[1,2]{\fnm{Xinyang} \sur{Pan}}\equalcont{Xinyang Pan and Shi Yin are co-first authors.}

\author*[2]{\fnm{Shi} \sur{Yin}}\email{shiyin@iai.ustc.edu.cn}\equalcont{Xinyang Pan and Shi Yin are co-first authors.}

\author[2]{\fnm{Zujian} \sur{Dai}}

\author*[1,2,3]{\fnm{Lixin} \sur{He}}\email{helx@ustc.edu.cn}

\affil[1]{\orgdiv{Anhui Province Key Laboratory of Quantum Network}, \orgname{University of Science and Technology of China}, \orgaddress{\city{Hefei}, \state{Anhui}, \postcode{230026}, \country{China}}}

\affil[2]{\orgdiv{Institute of Artificial Intelligence}, \orgname{Hefei Comprehensive National Science Center}, \orgaddress{\city{Hefei}, \state{Anhui}, \postcode{230088}, \country{China}}}

\affil[3]{\orgdiv{Hefei National Laboratory}, \orgname{University of Science and Technology of
  China},\orgaddress{\city{Hefei}, \state{Anhui}, \postcode{230088}, \country{China}}}

\abstract{
Machine-learned Hamiltonians can accelerate electronic-structure calculations, but accurate real-space Hamiltonian matrix elements alone do not guarantee reliable predictions of quantum responses. We introduce NextHAM-V2, a physics-informed
Transformer that embeds inversion parity into local-frame $SO(2)$ operators.
This establishes a bijective reparameterization of all symmetry-allowed directional $O(3)$ tensor-product paths,
reducing angular-coupling complexity from the dense $\mathcal{O}(L^6)$ upper bound to $\mathcal{O}(L^3)$
while preserving exact $O(3)$ equivariance. Joint real- and reciprocal-space supervision
targets Hamiltonian accuracy and wavefunction fidelity.
With angular orders up to $l=7$, NextHAM-V2 reduces real-space Hamiltonian error by 46\%
(1.417 to 0.770 meV) relative to NextHAM-V1 across 3,000 structures spanning 68 elements.
In a centrosymmetric crystal, enforcing inversion equivariance suppresses spurious symmetry-forbidden second-order
optical responses by four to five orders of magnitude despite comparable band-energy errors.
The model captures Rashba splittings, intrinsic spin Hall conductivity, and Berry curvature
without property-specific fine-tuning, demonstrating a unified approach to predicting
electronic properties and quantum responses.
}

\maketitle

\section{Introduction}
\label{sec1}

Many electronic properties of quantum materials cannot be fully characterized by their energy spectra alone.
Spin--orbit-induced band splittings, such as the Rashba effect, reflect the spinor character of electronic states.
Geometric and response properties, including Berry curvature, intrinsic spin Hall conductivity, second-harmonic generation (SHG), and shift current, depend sensitively on electronic wavefunctions, interband matrix elements, and crystal symmetries \citep{manchon2015new,xiao2010berry,sinova2015spin,sipe2000second}.
Reliable predictions of these properties therefore require Hamiltonians that accurately describe electronic states and preserve the relevant crystal symmetries.

Density functional theory (DFT) provides a first-principles framework for predicting electronic structures and related physical properties, but its computational cost limits large-scale materials exploration. Machine learning of electronic Hamiltonians offers an efficient alternative by directly predicting Hamiltonian matrices from atomic structures.
Since DeepH was introduced \citep{li2022deeph}, substantial progress has been made in Hamiltonian learning architectures and training strategies, including \(E(3)\)-equivariant models \citep{gong2023general}, equivariant quantum Hamiltonian networks \citep{DBLP:conf/icml/YuXQQJ23}, self-consistency-aware training \citep{zhang2024self}, and efficient local-coordinate Transformers \citep{wang2024deeph}. Our previous work, NextHAM-V1 \citep{yin2026advancing}, introduced physics-informed residual learning based on a zeroth-step Hamiltonian, enabling transferable Hamiltonian prediction across chemically diverse materials. More recently, machine-learned Hamiltonians have also been employed to calculate downstream physical properties, including Berry curvature and valley-related properties, nonlinear optical and spin Hall responses, and optoelectronic properties in large-scale systems \citep{zhong2026unihamgnn,yu2026twistedSrTiO3,schwade2026hamster}.
Despite these advances, simultaneously achieving high predictive accuracy and broad chemical transferability while preserving exact spatial equivariance and reliably predicting wavefunction-sensitive physical properties remains challenging.

Conventional \(E(3)\)-equivariant architectures represent angular dependence using \(SO(3)\) irreducible representations coupled through Clebsch--Gordan tensor products, with inversion encoded by parity labels. For fixed channel multiplicities, dense tensor-product evaluation has an angular-coupling complexity with an \(\mathcal{O}(L^6)\) upper bound, making high-order representations computationally expensive. Local-frame \(SO(2)\) formulations offer a more efficient alternative by aligning interatomic directions with local axes and exploiting the resulting decoupling of magnetic quantum number channels, lowering the angular-coupling complexity to \(\mathcal{O}(L^3)\). This strategy has been adopted in atomistic modeling and extended to Hamiltonian learning, as exemplified by eSCN and DeepH-2 \citep{scmr,wang2024deeph}.
However, \(SO(2)\) equivariance about the local axis alone does not enforce the inversion-parity selection rules required for full \(O(3)\) equivariance. Since inversion determines the allowed orbital couplings and constrains physical response tensors, rotational equivariance alone cannot guarantee symmetry-consistent Hamiltonians or reliable predictions of symmetry-sensitive responses.
Developing a local-frame formulation that combines the computational efficiency of \(SO(2)\) interactions with exact inversion equivariance therefore remains an important challenge.

To address these challenges, we introduce NextHAM-V2, a parity-preserving local-frame \(SO(2)\)-equivariant framework for high-precision Hamiltonian learning. By incorporating inversion-parity selection rules directly into the local \(SO(2)\) operators, we establish a bijective reparameterization of all symmetry-allowed directional \(O(3)\)-equivariant tensor-product paths. This construction retains the complete \(O(3)\)-allowed coupling space while preserving the computational efficiency of local-frame formulations. Building on the physics-informed residual-learning framework of NextHAM-V1 \citep{yin2026advancing}, we further develop a parity-staged Transformer to support substantially higher angular momenta. Relative to NextHAM-V1, the hidden equivariant representation expands from 392 to 1,672 components, while the maximum angular momentum increases from \(l=4\) to \(l=7\).
To improve wavefunction fidelity beyond real-space supervision, we retain the reciprocal-space loss introduced in NextHAM-V1 \citep{yin2026advancing}, which constrains the predicted Hamiltonian matrix elements in the DFT Bloch-state basis.
Together, these design choices combine physical priors, exact symmetry constraints, and efficient high-order representations to improve Hamiltonian prediction across diverse chemical compositions.

We evaluate NextHAM-V2 on the Materials-HAM-SOC benchmark, comprising 3,000 structures spanning 68 elements.
On the same test set and using an identical evaluation protocol,
NextHAM-V2 reduces the real-space Hamiltonian Gauge MAE
by 46\% relative to NextHAM-V1 (1.417 to 0.770 meV).
To assess physical reliability beyond matrix-element accuracy,
we compare the derived observables directly with DFT.
For centrosymmetric 2H bilayer WSe$_2$,
exact inversion equivariance suppresses spurious
symmetry-forbidden SHG and shift-current signals by four to five
orders of magnitude despite comparable band-energy errors.
Further benchmarks show that NextHAM-V2,
without property-specific fine-tuning, reproduces SOC band structures
and strain-dependent Rashba splitting trends, as well as the broad
profiles of intrinsic spin Hall conductivity and
the main features of momentum-resolved Berry curvature
across bulk and two-dimensional materials.
Together, these results demonstrate the ability of
NextHAM-V2 to combine accurate Hamiltonian prediction with reliable
descriptions of wavefunction-sensitive physical properties.

\section{Results}\label{sec2}
\subsection{A parity-preserving SO(2) formulation for exact $E(3)$ equivariance}
\label{subsec:theory}

Figure~\ref{fig:nextham-v2-framework} summarizes the complete NextHAM-V2
workflow. Following NextHAM-V1~\citep{yin2026advancing}, the model combines the
zeroth-step Hamiltonian $H^{(0)}$ with relative geometric descriptors and learns the
self-consistency correction $\Delta H$. NextHAM-V2 replaces the angular coupling in
the edge-centered Transformer by parity-preserving $SO(2)$ interactions. The reconstructed Hamiltonian is supervised jointly in real space and in
low-energy, high-energy, and cross-subspace sectors of reciprocal space.

\begingroup
\captionsetup{font={color=black},labelfont={color=black}}
\begin{figure*}[t]
\centering
\includegraphics[width=\textwidth]{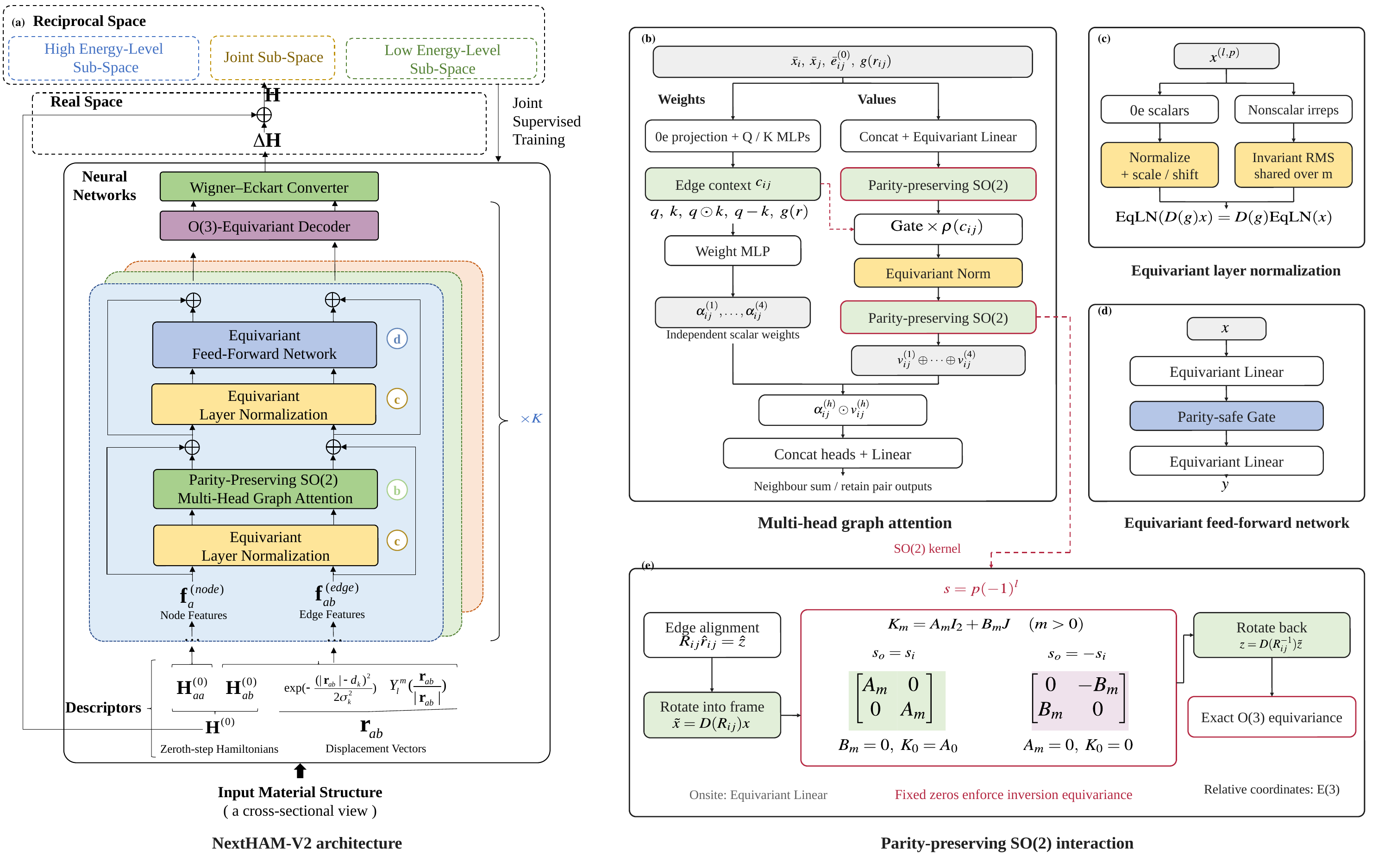}
\caption{\textcolor{black}{Overview of NextHAM-V2. (a) The atomic structure,
zeroth-step onsite and intersite Hamiltonian blocks, radial functions, and directional
features initialize node and edge representations. A stack of edge-centered equivariant
Transformer blocks predicts $\Delta H$, which is combined with $H^{(0)}$ and trained
with joint real- and reciprocal-space supervision. (b) Each multi-head graph-attention
block constructs independent invariant scalar weights while its value branch applies
two parity-preserving $SO(2)$ interactions; the first three blocks aggregate neighboring
edges, whereas the final block retains pair-resolved outputs. (c) Equivariant layer normalization. (d) Equivariant feed-forward module
with invariant scalar gating. (e) For non-onsite edges, features are rotated to an edge-aligned frame, acted
on by parity-constrained $SO(2)$ kernels, and rotated back. Fixed-zero kernel
components enforce inversion equivariance; onsite interactions use an equivariant
linear map, and relative coordinates preserve translation equivariance.}}
\label{fig:nextham-v2-framework}
\end{figure*}
\endgroup

A conventional $O(3)$-equivariant interaction couples an input irreducible tensor to the spherical-harmonic representation of an edge direction through a Clebsch--Gordan (CG) tensor product. Direct evaluation sums over all admissible input orders $l_i$, directional orders $l_f$, output orders $l_o$, and their magnetic indices, so its computational cost increases rapidly with angular order. For each non-onsite edge, NextHAM-V2 introduces a local frame in which the edge direction $\widehat{\mathbf r}$ is aligned with the local $z$ axis. In this frame, $Y_{l_fm_f}(\widehat{\mathbf z})\propto\delta_{m_f0}$ and the CG selection rule reduces to $m_o=m_i$. Different $|m|$ sectors therefore decouple: $m=0$ forms a one-dimensional sector, whereas each pair $m>0$ and $-m$ forms a two-dimensional sector.

Let $\widetilde{\mathbf x}_m^{(l_i)}$ and $\widetilde{\mathbf w}_m^{(l_o)}$ denote the input and output channel vectors at magnetic index $m$ in the edge-aligned frame. For fixed $(l_i,l_o)$, the local $SO(2)$ action for $m>0$ is
\begin{equation}
\begin{pmatrix}
\widetilde{\mathbf w}_m^{(l_o)}\\[2pt]
\widetilde{\mathbf w}_{-m}^{(l_o)}
\end{pmatrix}
=K_m^{l_i\rightarrow l_o}
\begin{pmatrix}
\widetilde{\mathbf x}_m^{(l_i)}\\[2pt]
\widetilde{\mathbf x}_{-m}^{(l_i)}
\end{pmatrix},\qquad m>0.
\label{eq:main-so2-block}
\end{equation}
The block operator has the structure
\begin{equation}
K_m^{l_i\rightarrow l_o}=
\begin{pmatrix}
\widetilde h_m&-\widetilde h_{-m}\\
\widetilde h_{-m}&\widetilde h_m
\end{pmatrix}.
\label{eq:main-so2-kernel}
\end{equation}
For $m=0$, the corresponding one-dimensional action is
\begin{equation}
\widetilde{\mathbf w}_0^{(l_o)}
=\widetilde h_0\widetilde{\mathbf x}_0^{(l_i)}.
\label{eq:main-so2-zero}
\end{equation}
Here $\widetilde h_m$, $\widetilde h_{-m}$, and $\widetilde h_0$ are learnable parameter matrices from the input channel space to the output channel space. For fixed $(l_i,l_o)$, these coefficients are an invertible linear reparameterization of the CG-path coefficients (Appendices~\ref{app:theory-real-basis} and~\ref{app:theory-reparameterization}).

Spatial inversion determines which of the two coefficient families is permitted. For an $O(3)$ irrep channel, $l$ is its angular order and $p\in\{+1,-1\}$ is its inversion eigenvalue, corresponding to the labels $e$ and $o$, respectively. Define $s=p(-1)^l$. The sign $s$ specifies whether the channel parity agrees with ($s=+1$) or is opposite to ($s=-1$) the parity of a spherical harmonic of order $l$. Writing $s_i$ and $s_o$ for the input and output signs, inversion equivariance requires
\begin{align}
s_o=s_i:
&\quad \widetilde h_{-m}=0,\qquad m>0,\\
s_o=-s_i:
&\quad \widetilde h_m=0\quad (m>0),
\qquad \widetilde h_0=0.
\label{eq:main-so2-parity}
\end{align}
The hidden input channels used by the $SO(2)$ interactions in NextHAM-V2 all have $s_i=+1$. Only the coefficients allowed by Eq.~\eqref{eq:main-so2-parity} are learned.

The local frame may be rotated about the edge axis. Each $K_m$ intertwines the input and output actions of this residual $SO(2)$ rotation, so the interaction in the global frame is independent of the local-frame choice (Appendix~\ref{app:theory-commutant}).

\vskip 0.25cm
\begin{theorem}[Exact equivariance and tensor-product equivalence]
\label{thm:exact-e3}
For every pair of input and output irreducible representations, the parity-preserving $SO(2)$ operator defined by Eqs.~\eqref{eq:main-so2-block}--\eqref{eq:main-so2-zero} and Eq.~\eqref{eq:main-so2-parity} is a bijective reparameterization of all symmetry-allowed directional $O(3)$ tensor-product paths. After the local result is rotated back to the global frame, the interaction is independent of the local-frame gauge and is exactly $O(3)$ equivariant.
\end{theorem}
\vskip 0.25cm

Together with relative periodic coordinates, invariant scalar gating, and equivariant linear maps, this result establishes exact $E(3)$ equivariance of the complete NextHAM-V2 network. For fixed channel multiplicities and dense angular orders up to $L$, the $SO(2)$ angular coupling and local-frame rotations both scale as $\mathcal O(L^3)$, whereas direct dense tensor-product evaluation has an $\mathcal O(L^6)$ upper bound. Technical derivations and proofs are provided in Appendix~\ref{app:theory-proof}.

The reduced angular-coupling complexity allows the maximum angular order
in the first three interaction blocks to increase from $l=4$ in NextHAM-V1
to $l=7$ in NextHAM-V2 while retaining exact rotational and inversion
equivariance. Appendix~\ref{app:implementation-network} gives the full
hidden representations.


\subsection{Real-space Hamiltonian accuracy across chemical space}
\label{subsec:hamiltonian-accuracy}

We assess real-space Hamiltonian accuracy across chemical compositions using the
Materials-HAM-SOC benchmark introduced with NextHAM-V1~\citep{yin2026advancing}.
For this comparison, we use the same training, validation, and test splits as NextHAM-V1. The test set comprises $3{,}000$ structures spanning 68 elements. As shown in Table~\ref{vis_H_table}, NextHAM-V2 yields an overall Gauge MAE of $0.770\,\mathrm{meV}$,
a reduction of approximately $46\%$ from the $1.417\,\mathrm{meV}$ reported for
NextHAM-V1. The corresponding zeroth-step Hamiltonian baseline is
$2.607\,\mathrm{meV}$. The output head learns a real-valued same-spin correction
to $H^{(0)}$ [Eq.~\eqref{eq:appendix-spin-output}], so the overall error
characterizes the combined prior and learned correction.

\begin{table}[htbp]
\begin{small}
\centering
\caption{Gauge MAE in real space on the Materials-HAM-SOC test set, resolved
into real and imaginary components for four spin blocks. For the zero-matrix and zeroth-step baselines and for NextHAM-V2, we determine the energy shift separately for each Hamiltonian and each of the $3{,}000$ test structures using Eq.~\eqref{eq:evaluation-shift}. The overall Gauge MAE includes all valid matrix elements within the distance cutoff, with equal weight assigned to each structure. NextHAM-V1 results are taken from
Ref.~\citep{yin2026advancing}. All values are in meV.}
\label{vis_H_table}
\renewcommand{\arraystretch}{1.2}
\setlength{\tabcolsep}{2.0pt}
\begin{tabular}{lcccccccc}
\toprule
\multirow{3}{*}{Spin block}
& \multicolumn{2}{c}{$\operatorname{MAE}_{\mathrm{g}}(\mathbf{0}, \mathbf{H}^{(T)})$}
& \multicolumn{2}{c}{$\operatorname{MAE}_{\mathrm{g}}(\mathbf{H}^{(0)}, \mathbf{H}^{(T)})$}
& \multicolumn{4}{c}{$\operatorname{MAE}_{\mathrm{g}}(\mathbf{H}^{(0)}+\widehat{\Delta\mathbf{H}}, \mathbf{H}^{(T)})$} \\
\cmidrule(lr){2-3} \cmidrule(lr){4-5} \cmidrule(lr){6-9}
& \multicolumn{2}{c}{} & \multicolumn{2}{c}{}
& \multicolumn{2}{c}{NextHAM-V1} & \multicolumn{2}{c}{NextHAM-V2} \\
\cmidrule(lr){6-7} \cmidrule(lr){8-9}
& Real & Imag & Real & Imag & Real & Imag & Real & Imag \\
\midrule
$\uparrow\uparrow$      & $149.145$ & $0.294$ & $5.214$ & $< 0.001$ & $2.834$ & $< 0.001$ & $1.540$ & $< 0.001$ \\
$\uparrow\downarrow$   & $0.301$ & $0.300$ & $< 0.001$ & $< 0.001$ & $< 0.001$ & $< 0.001$ & $< 0.001$ & $< 0.001$ \\
$\downarrow\uparrow$   & $0.301$ & $0.300$ & $< 0.001$ & $< 0.001$ & $< 0.001$ & $< 0.001$ & $< 0.001$ & $< 0.001$ \\
$\downarrow\downarrow$ & $149.145$ & $0.294$ & $5.214$ & $< 0.001$ & $2.834$ & $< 0.001$ & $1.540$ & $< 0.001$ \\
\midrule
Overall & \multicolumn{2}{c}{$74.914$} & \multicolumn{2}{c}{$2.607$}
& \multicolumn{2}{c}{$1.417$} & \multicolumn{2}{c}{\textbf{0.770}} \\
\bottomrule
\end{tabular}
\end{small}
\end{table}

\begin{figure}[htbp]
\centering
\includegraphics[width=\textwidth]{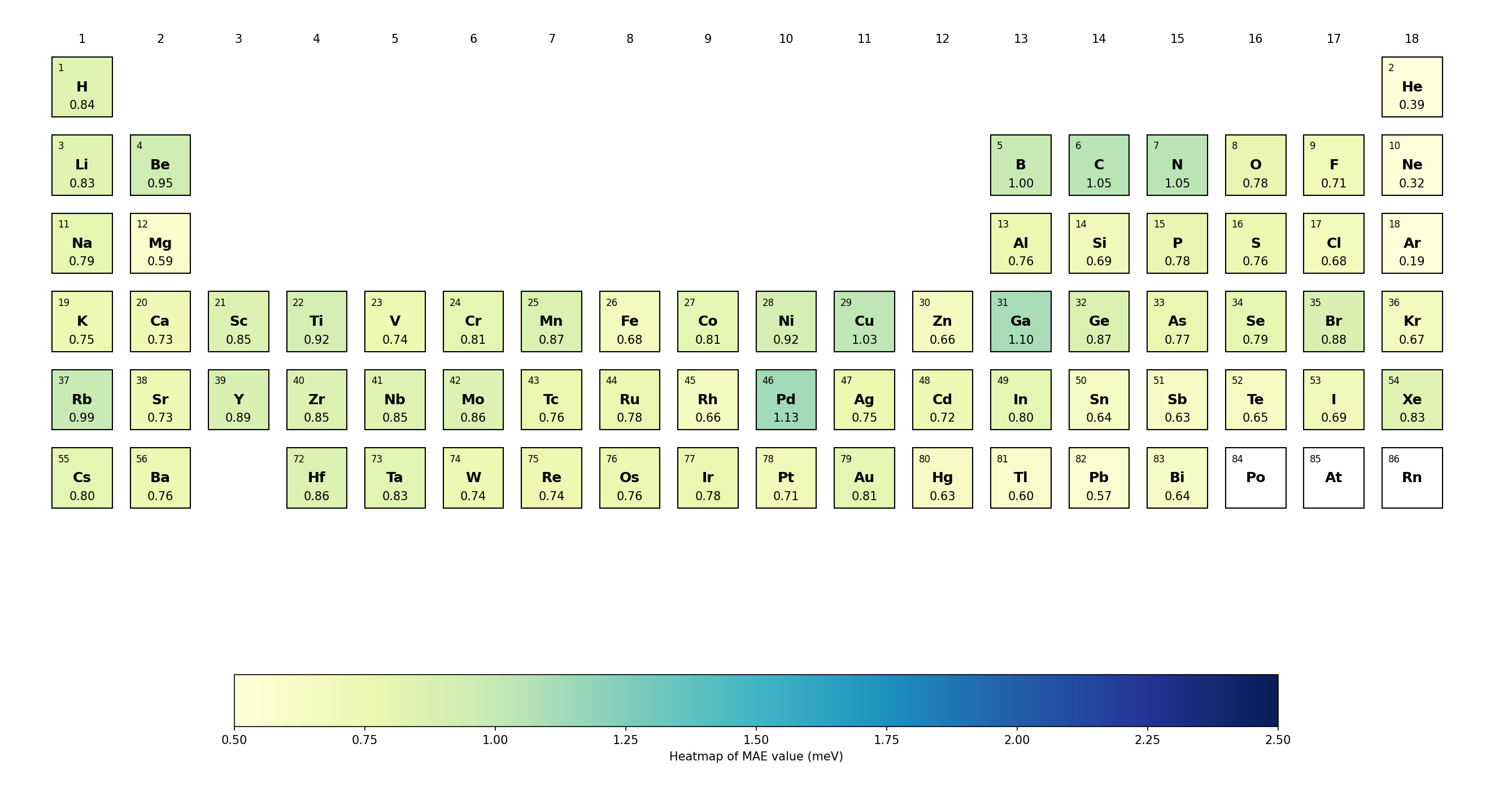}
\caption{Element-resolved Hamiltonian error on the Materials-HAM-SOC test set.
Each cell reports the mean structure-level Gauge MAE over all test structures
containing the indicated element. Values printed in the cells and encoded by color
are in meV; blank cells denote elements absent from the test set.}
\label{fig:element-mae}
\end{figure}

Figure~\ref{fig:element-mae} shows the mean Gauge MAE for structures containing each of the 68 elements. All element-resolved means are below $1.2\,\mathrm{meV}$, with the largest value of $1.131\,\mathrm{meV}$ for Pd.
Appendix~\ref{app:evaluation-metric} defines the Gauge MAE, and
Appendix~\ref{app:hamiltonian-benchmark} describes the element-grouping procedure.

The real-space Hamiltonian MAE is a protocol-dependent metric, as its value depends on the localized basis, cutoff radius, matrix elements included in the evaluation, and averaging convention. For example, including a large number of weakly coupled matrix elements with small errors can lower the reported MAE even if the accuracy of matrix elements most relevant to a target observable remains unchanged. Therefore, MAE values reported in different studies are not directly comparable unless consistent evaluation protocols are used. We complement this metric with direct comparisons of physical observables against DFT to assess the reliability of the predicted Hamiltonians.

\subsection{Exact spatial inversion equivariance is essential for symmetry-governed optical responses}
\label{subsec:inversion-ablation}

\begin{figure}[htbp]
\centering
\includegraphics[width=\textwidth]{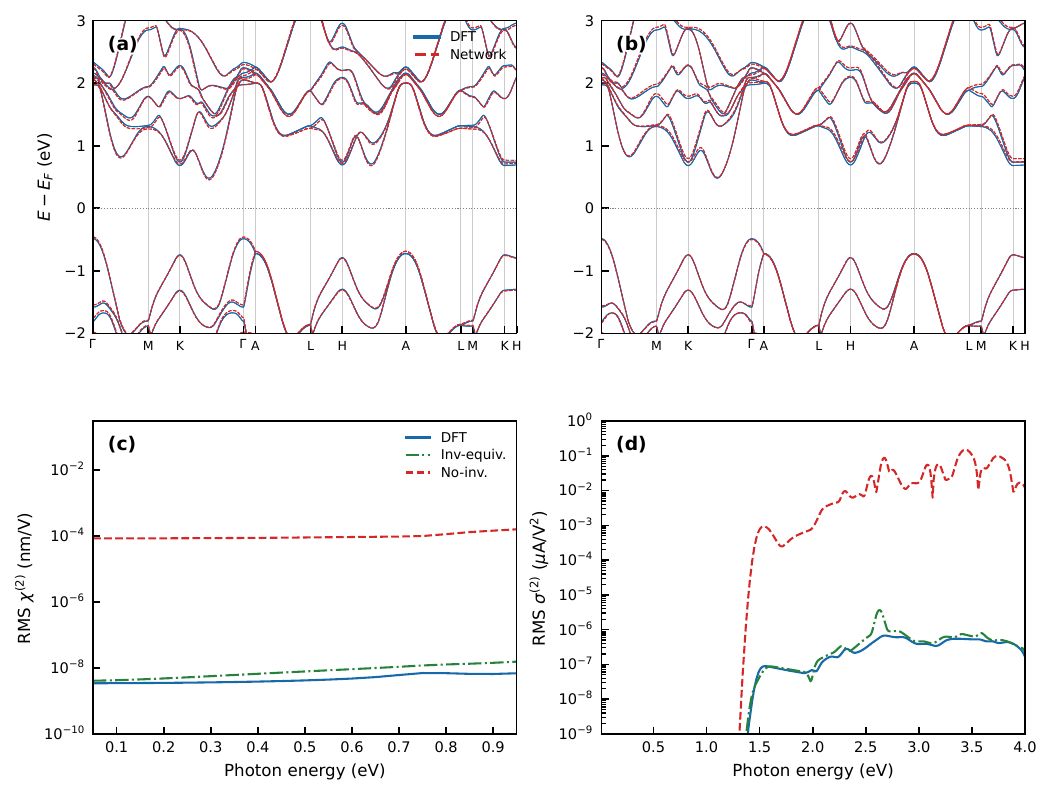}
\caption{Controlled inversion-symmetry ablation for centrosymmetric 2H bilayer WSe$_2$.
(a,b) DFT bands (blue solid lines) and model predictions (red dashed lines) for the inversion-equivariant and parity-unconstrained models, respectively; each spectrum is aligned to its own Fermi level. (c) SHG and (d) shift-current RMS over tensor components at each photon energy. Blue solid, green dash-dotted, and red dashed lines denote the DFT reference, inversion-equivariant model, and parity-unconstrained model.
The suppression factors are defined as the ratios of the global RMS residuals of the parity-unconstrained and inversion-equivariant models, evaluated over all sampled photon energies and tensor components.}
\label{fig:inversion-ablation}
\end{figure}

We next examine how imposing inversion parity in the $SO(2)$ interaction affects nonlinear optical responses. For this controlled ablation, we use centrosymmetric 2H bilayer WSe$_2$.
The parity-preserving NextHAM-V2 model enforces the inversion constraint, whereas an otherwise matched model removes it.
Inversion symmetry requires the electric-dipole SHG and shift-current tensors of this structure to vanish, making their residuals a direct test of symmetry fidelity beyond spectral accuracy.
The two models are trained independently and evaluated at the same inference precision, with identical post-processing in PYATB \cite{jin2023pyatb} (Fig.~\ref{fig:inversion-ablation} and Methods).
No symmetry projection is applied to either the predicted responses or the DFT reference.

Across the $[-2,3]\,\mathrm{eV}$ energy window [Fig.~\ref{fig:inversion-ablation}(a,b)], both models reproduce the DFT band dispersions closely, yielding comparable band-energy MAEs of $19.54\,\mathrm{meV}$ for the inversion-equivariant model and $18.85\,\mathrm{meV}$ for the unconstrained model. Enforcing exact inversion equivariance suppresses the global RMS residuals of the symmetry-forbidden SHG and shift current by factors of approximately $1.09\times10^4$ and $6.05\times10^4$, respectively [Fig.~\ref{fig:inversion-ablation}(c,d)]. The SHG residual of the inversion-equivariant model approaches
the numerical floor of the gauge-consistent DFT reference
(Appendix~\ref{app:implementation-response}).

In a centrosymmetric crystal, contributions from inversion-related $\mathbf{k}$ points cancel in the electric-dipole SHG and shift-current tensors.
The parity-unconstrained model does not enforce this cancellation at the Hamiltonian level, allowing parity-inconsistent eigenstates and interband matrix elements to leave residual contributions to both responses.
Enforcing parity in the interaction preserves the required transformation laws by construction and suppresses these residuals.

\subsection{Accuracy of derived electronic observables}
\label{subsec:downstream-generalization}

From the predicted real-space Hamiltonians, we compute band
dispersions including spin-orbit coupling (SOC),
strain-dependent Rashba splittings, intrinsic spin Hall
conductivity (SHC), Berry curvature, and shift current,
without property-specific fine-tuning.
Band dispersions and Rashba splittings probe spectral
accuracy and SOC effects, whereas SHC, Berry curvature, and shift
current also depend on the eigenstates and interband matrix elements.
For each comparison, DFT and NextHAM-V2 calculations use
identical crystal geometries, overlap matrices, and Brillouin-zone
sampling, together with identical response parameters where applicable.
All crystal structures evaluated below were excluded from the
training set.
Details of the training datasets and response calculations are given in Appendices~\ref{app:implementation-data} and~\ref{app:implementation-response}, respectively.

\subsubsection{SOC bands in bulk structures and strain-dependent Rashba splitting}
\label{subsubsec:band-transfer}

\begin{figure}[htbp]
\centering
\includegraphics[width=\textwidth]{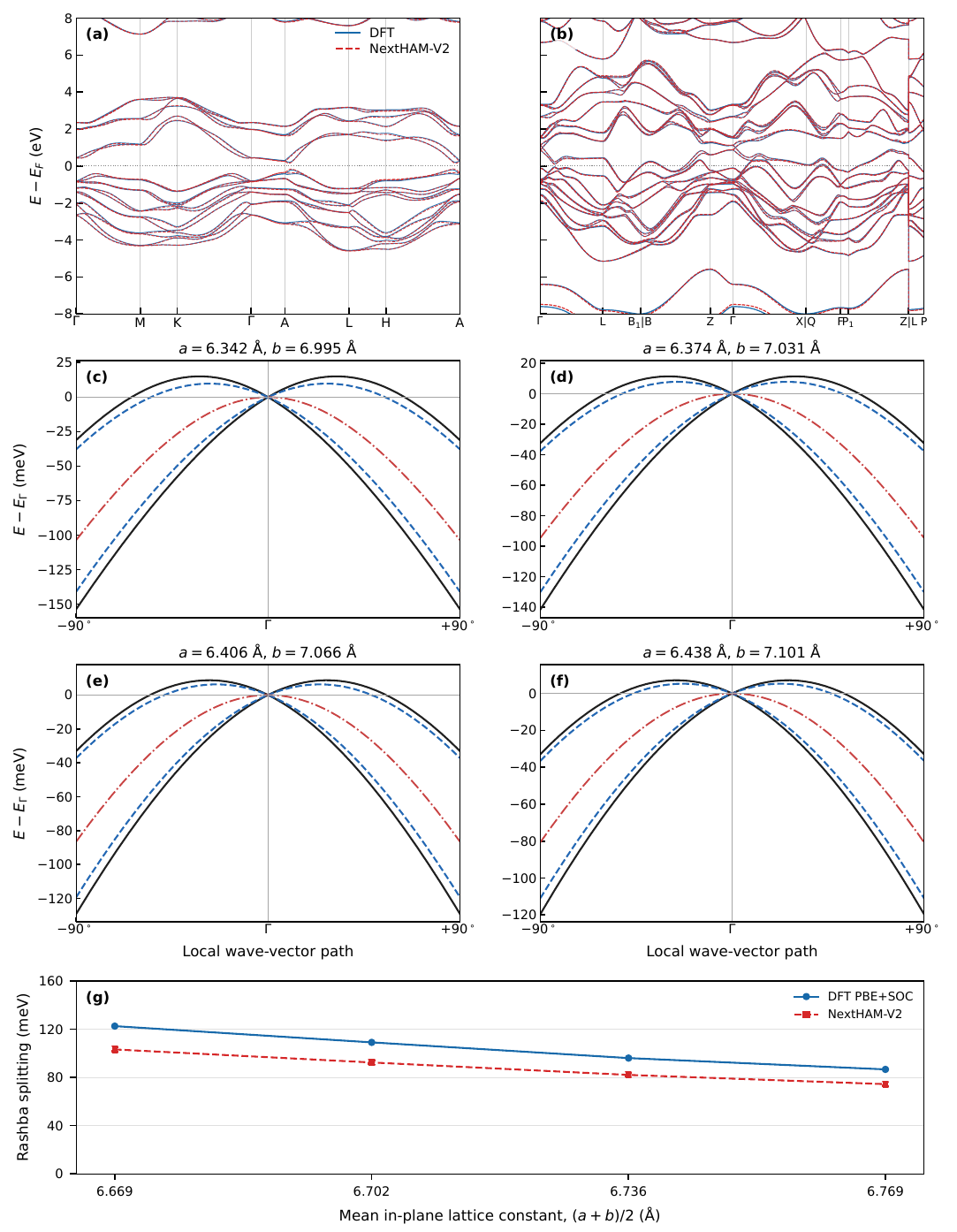}
\caption{SOC electronic structures and strain-dependent Rashba splitting. (a,b) ABACUS PBE+SOC bands for bulk BiTeI and GeSbTe$_3$, respectively, compared with NextHAM-V2; each spectrum is aligned to its own Fermi level. (c--f) Rashba bands for four BaZrSe$_3$ fixed-cell structures with the lattice constants specified in the text; black solid, red dash-dotted, and blue dashed curves denote DFT PBE+SOC, DFT PBE without SOC, and NextHAM-V2. (g) Splitting along the common $90^\circ$ direction versus the mean in-plane lattice constant.}
\label{fig:soc-strain-generalization}
\end{figure}

Panels (a,b) of Fig.~\ref{fig:soc-strain-generalization} show the SOC band dispersions of bulk BiTeI and GeSbTe$_3$. NextHAM-V2 follows the main band features of both materials over the displayed energy window.

Panels (c--f) examine the response to controlled structural changes in four BaZrSe$_3$ slabs derived from the same 10-atom orthorhombic cell. The in-plane lattice constants $(a,b)$ are $(6.3422,6.9955)$, $(6.3741,7.0306)$, $(6.4060,7.0658)$, and $(6.4378,7.1009)\,\text{\AA}$, respectively, while $c=26.7260\,\text{\AA}$ and all lattice angles remain fixed at $90^\circ$. The internal coordinates are retained from the corresponding input structures. For each structure, we compare the DFT and NextHAM-V2 splittings along the common $90^\circ$ direction, where DFT gives the largest splitting, using the same band pair and energy reference at $\Gamma$.

Panel (g) summarizes the Rashba splitting as a function of the mean in-plane lattice constant. As this lattice constant increases, the DFT splitting decreases from $122.5$ to $86.6\,\mathrm{meV}$, while the model prediction decreases from $103.2$ to $74.4\,\mathrm{meV}$. Despite a slight underestimation, NextHAM-V2 achieves good quantitative agreement with DFT, capturing both the magnitude and the monotonic decrease of the Rashba splitting with increasing in-plane lattice constant.

\subsubsection{Spin Hall conductivity, Berry curvature, and shift current}
\label{subsubsec:shc-transfer}

\begin{figure}[htbp]
\centering
\includegraphics[width=\textwidth]{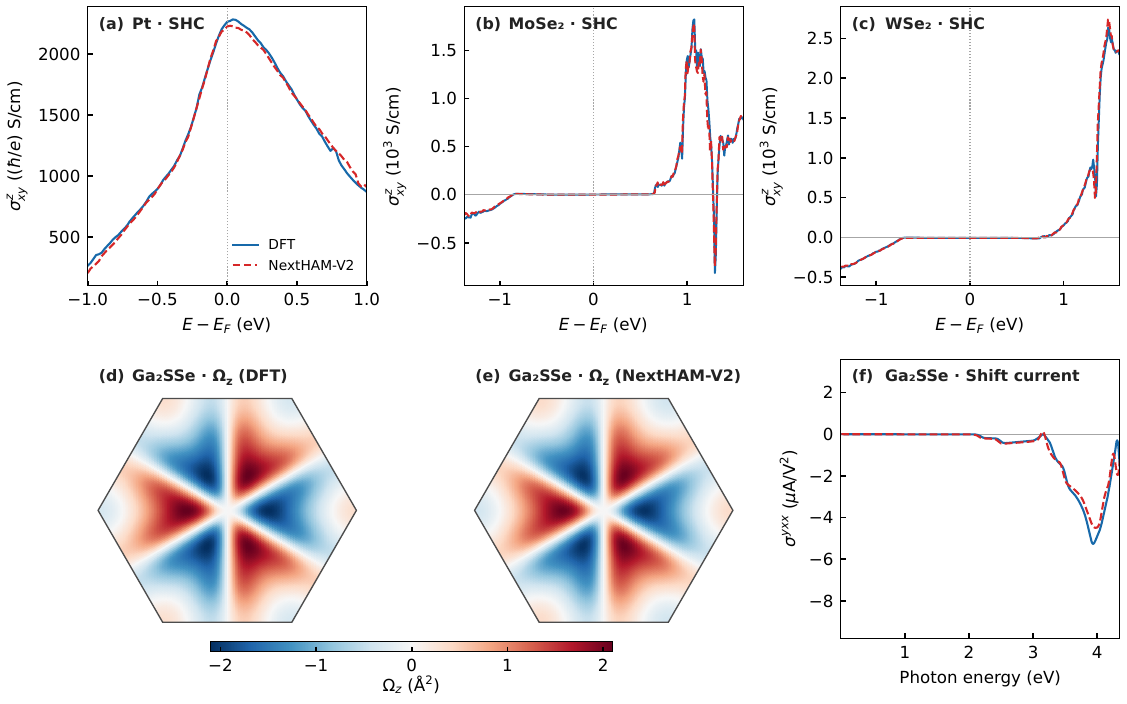}
\caption{Wavefunction-sensitive response properties.
(a--c) Intrinsic SHC of fcc Pt, bulk 2H MoSe$_2$, and
bulk 2H WSe$_2$, respectively, plotted as a function of
$E-E_F$. Blue solid and red dashed curves denote DFT
PBE+SOC and NextHAM-V2, respectively.
(d,e) Occupied-state Berry curvature $\Omega_z(\mathbf{k})$
of monolayer Ga$_2$SSe from DFT PBE+SOC and NextHAM-V2,
respectively, across the first Brillouin zone on a
$120\times120\times1$ mesh. The maps share a linear
color scale.
(f) Shift-current conductivity $\sigma^{yxx}$ of the same
monolayer calculated on a $1000\times1000\times1$ mesh
with $0.05$~eV Gaussian broadening. Blue solid and red
dashed curves denote DFT and NextHAM-V2, respectively.}
\label{fig:quantum-responses}
\end{figure}

Figure~\ref{fig:quantum-responses} presents three types of
wavefunction-sensitive physical responses calculated from the
predicted Hamiltonians.

Panels (a--c) show the intrinsic spin Hall conductivity (SHC)
of fcc Pt and bulk 2H MoSe$_2$ and WSe$_2$, respectively.
At the Fermi level of Pt, the DFT and NextHAM-V2 SHC values
are $2.26\times10^3$ and $2.22\times10^3\,
(\hbar/e)\,\mathrm{S/cm}$, respectively, demonstrating
close quantitative agreement. For the two bulk TMDs,
NextHAM-V2 reproduces the broad energy-dependent response
profiles and their distinct magnitudes, capturing the
material dependence of the intrinsic SHC.

Panels (d,e) compare the occupied-state Berry curvature
$\Omega_z(\mathbf{k})$ of monolayer Ga$_2$SSe in its
four-atom Janus structure. Both maps exhibit six lobes of
alternating sign around $\Gamma$, with opposite signs
between opposite lobes. Over the full
$120\times120\times1$ mesh, the mean absolute difference
between the two maps is $0.0304\,\mathrm{\AA}^2$.
The maximum values of $|\Omega_z|$ are
$2.100\,\mathrm{\AA}^2$ for DFT and
$2.068\,\mathrm{\AA}^2$ for NextHAM-V2.
These results demonstrate that the predicted Hamiltonian
captures both the momentum-space distribution and the
characteristic magnitude of the Berry curvature.

Panel (f) shows the shift-current response $\sigma^{yxx}$ of the same monolayer, describing a current
along $y$ induced by light polarized along $x$. Within the energy range shown, NextHAM-V2 reproduces
the first pronounced negative peak with good quantitative accuracy.
The peak occurs at $3.94$~eV in DFT and $3.97$~eV in NextHAM-V2, with corresponding values of
$-5.26$ and $-4.50\,\mu\mathrm{A/V^2}$, respectively.
Together with the symmetry-forbidden response test in
centrosymmetric WSe$_2$, this result demonstrates the
model's ability to both suppress spurious optical responses
and capture finite nonlinear optical responses.

\section{Discussion}\label{sec:discussion}

NextHAM-V2 addresses the trade-off between angular scalability and exact $E(3)$ symmetry in Hamiltonian learning by embedding inversion-parity selection rules into local-frame $SO(2)$ operators.
The resulting bijective reparameterization retains the full symmetry-allowed directional $O(3)$ coupling space while reducing angular-coupling complexity from the dense $\mathcal{O}(L^6)$ upper bound to $\mathcal{O}(L^3)$ for fixed channel multiplicities. Beyond Hamiltonian learning, this construction provides a general strategy for developing efficient high-order equivariant neural networks without sacrificing exact spatial symmetry. Combining high-order equivariant representations with physics-informed residual learning and joint real- and reciprocal-space supervision, NextHAM-V2 reduces the real-space Hamiltonian MAE by 46\% relative to NextHAM-V1 across 68 elements.
More importantly, the real-space Hamiltonian MAE is protocol-dependent, and accurate band energies alone do not guarantee physically reliable responses.
The 2H bilayer WSe$_2$ ablation shows that exact inversion equivariance suppresses symmetry-forbidden nonlinear-optical residuals by four to five orders of magnitude despite comparable band-energy errors.
These findings highlight the importance of evaluating learned Hamiltonians beyond conventional matrix-element and spectral errors, with particular attention to wavefunction fidelity, symmetry consistency, and the accuracy of derived physical observables.

Unlike models trained directly on individual physical properties, Hamiltonian learning provides a unified, physics-grounded representation of electronic structure. Without property-specific fine-tuning, NextHAM-V2 enables calculations of SOC band structures, Rashba splittings, intrinsic spin Hall conductivity, Berry curvature, and shift current. The complementary results for centrosymmetric WSe$_2$ and noncentrosymmetric Ga$_2$SSe demonstrate the ability of NextHAM-V2 to suppress symmetry-forbidden optical responses while quantitatively capturing the first pronounced peak of a symmetry-allowed nonlinear optical response.
In nonlinear optics and bulk photovoltaics, strict parity preservation supports high-throughput screening of noncentrosymmetric materials with strong second-harmonic generation (SHG) or shift-current responses while suppressing symmetry-forbidden false positives. In spintronics and valleytronics, calculations of spin Hall conductivity, Rashba splitting, and Berry curvature can accelerate the search for spin-orbit torque and valley-active platforms.
Furthermore, the locality and sparsity of the Hamiltonian representation offer a route towards electronic-structure and response calculations in large, complex systems, including defects, interfaces, strain gradients, and twisted moir\'e superlattices.

Beyond static database screening, NextHAM-V2 could serve as a physics-grounded evaluator in autonomous materials-discovery loops.
Recent crystal generators, such as MatterGen~\citep{zeni2025mattergen} and NextCrystal~\citep{mu2026nextcrystal}, enable efficient exploration of chemical and structural spaces, yet evaluating complex electronic properties and quantum responses remains a computational bottleneck. Integrating these generative models with NextHAM-V2 could establish a closed-loop workflow for structure generation, multi-property evaluation, and structural optimization. Predicted electronic properties and quantum responses could guide candidate selection and conditional generation, followed by selective first-principles calculations and experimental validation. Such integration offers a promising route towards inverse materials design targeting complex electronic functionalities.

Further improvements in the accuracy of fine band splittings and higher-energy optical responses could be pursued through more targeted reciprocal-space supervision. The current model targets non-magnetic crystals and learns a spin-independent, real-valued Hamiltonian correction on top of $H^{(0)}$, while retaining the spin--orbit coupling contributions from the reference Hamiltonian. Future extensions incorporating appropriate magnetic symmetries could enable studies of collinear and non-collinear magnets, altermagnets, and magnetic topological phases.

\FloatBarrier

\section{Methods}\label{sec3}
\subsection{Physics-informed residual Hamiltonian learning}\label{sec3_1}

NextHAM-V2 predicts the self-consistency correction to a zeroth-step Hamiltonian $H^{(0)}$ rather than reconstructing the electronic Hamiltonian from atomic identities alone. The onsite and intersite blocks of $H^{(0)}$ are decomposed into $O(3)$ irreducible tensors through a Wigner--Eckart transformation and used to initialize node and edge representations, respectively. Because orbital-product decompositions generate fragmented irreducible components ordered by shell pairs, NextHAM-V2 applies a canonical irrep reordering to consolidate matching $(l,p)$ channels into contiguous blocks before linear projection into the initial edge descriptors, and applies the exact inverse permutation prior to output reconstruction. Initial node states are gathered directly from the projected onsite ($r_{aa}=0$) blocks, encoding atomic identities and preliminary local electronic environments through $H^{(0)}$ without separate learnable element embeddings. Because $H^{(0)}$ is defined in the same localized-orbital basis, has the same block topology and obeys the same symmetry transformation law as the target Hamiltonian, it supplies a physically matched prior containing both chemical and preliminary electronic-structure information. The final prediction is a residual correction,
\begin{equation}
	\widehat H_{ab}=H_{ab}^{(0)}+
	\mathcal R_{\mathrm{WE}}\!\left(\mathcal L_{\mathrm{out}}\mathbf e_{ab}^{(4)}\right),
	\label{eq:main-residual-prediction}
\end{equation}
where $\mathcal R_{\mathrm{WE}}$ reconstructs the localized-orbital matrix block from the final pair-resolved irreducible tensors.

\subsection{Edge-centered equivariant Transformer}\label{sec3_transformer}

The model contains four pre-normalized edge-centered Transformer blocks. At the input of each block, equivariant layer normalization centers and normalizes $0e$ scalar channels while rescaling non-scalar irreps by an invariant component-averaged root-mean-square magnitude shared across magnetic components. Exploiting the parity selection rule, the architecture adopts a parity-staged representation hierarchy: the first three blocks operate strictly within a compact natural-parity ($s=+1$) hidden space up to $l=7$, whereas the fourth block expands the value heads to dual-parity ($s=\pm 1$) channels to generate all irreducible types required by orbital-product Hamiltonians. To decouple invariant scalar reasoning from angular propagation, each block projects the $0e$ components of the pre-normalized endpoint nodes into multi-head queries and keys, and fuses them together with their scaled elementwise products, pairwise differences, and 64 Gaussian radial basis functions into a shared invariant edge context. From this context, a lightweight head generates four independent scalar weights per edge without softmax normalization across neighboring edges, preserving absolute interatomic coupling scales rather than imposing neighborhood competition.

In parallel, the equivariant value path combines both pre-normalized endpoint nodes with the fixed $H^{(0)}$ edge descriptor through an equivariant linear projection and processes non-onsite pairs through two consecutive parity-preserving $SO(2)$ convolutions. The first convolution performs angular mixing followed by context-controlled parity-safe gating (combining internal $l=0$ feature scalars with the shared edge context to gate all $l>0$ irreps), continuous-filter channel-wise scaling driven by the same context, and equivariant normalization. The second convolution acts as a linear parity-preserving $SO(2)$ projection into the four equivariant value heads. For singular onsite pairs ($r_{ab}<10^{-10}\,\text{\AA}$), where the bond direction is undefined, the local-frame value path is bypassed in favor of a dedicated $O(3)$-equivariant linear branch. The first three blocks sum incoming head-weighted values to update node representations, thereby propagating the local electronic environment; the fourth block preserves the individual edge outputs required for Hamiltonian reconstruction. Both node and edge updates incorporate equivariant linear residual skip connections, and every block anchors on the fixed $H^{(0)}$ edge descriptor instead of recursively propagating intermediate edge states.

\subsection{Scalable parity-preserving equivariant interaction}\label{sec3_so2}

For a non-onsite pair, the feature tensors are rotated into an edge-aligned frame, mixed independently within each $|m|$ block according to Eqs.~\eqref{eq:main-so2-block}--\eqref{eq:main-so2-zero}, constrained by Eq.~\eqref{eq:main-so2-parity}, and then rotated back to the global frame. To ensure numerical stability in layered and high-symmetry crystals where interatomic vectors frequently align with the $\pm\widehat{\mathbf z}$ axis, each local-frame alignment uses Rodrigues' rotation formula away from the poles and switches to exact proper rotations ($I$ at $+\widehat{\mathbf z}$ and $\operatorname{diag}(1,-1,-1)$ at $-\widehat{\mathbf z}$) at the poles, avoiding coordinate singularities and improper-rotation artifacts. The corresponding ZYZ Wigner-$D$ matrices up to $l=7$ are computed once per crystal structure and reused across all interaction blocks via degree-batched tensor contractions that rotate all multiplicities of each angular order $l$ simultaneously.

Within the aligned frame, rotated features are reindexed from $l$-primary to $|m|$-primary layout, pairing $(+m,-m)$ components across all $l\ge|m|$ for dense blockwise mixing. Rather than evaluating unconstrained kernels and masking outputs afterward, the operator is implemented as a parity-split $SO(2)$ convolution that partitions target irreps into disjoint natural-parity ($s_o=+1$) and unnatural-parity ($s_o=-1$) branches. The natural-parity branch retains only symmetric $m>0$ couplings together with context-modulated $m=0$ mixing, whereas the unnatural-parity branch retains only antisymmetric $m>0$ couplings and enforces identically zero $m=0$ output. Because the first three trunk blocks output solely natural-parity channels, the unnatural-parity branch is omitted until the final readout block, avoiding redundant computation. The structured kernel commutes with every residual rotation about the edge axis, and the parity rule selects the kernel components compatible with inversion while allowing the final block to generate both natural- and unnatural-parity channels required by orbital products. The construction is equivalent to the corresponding $O(3)$ tensor product while evaluating only blockwise $(l_i,l_o,m)$ couplings, thereby reducing the angular cost for high-order representations. The forward computation is specified in Appendix~\ref{app:network-details}, and the proof is given in Appendix~\ref{app:theory-proof}.

\subsection{Training objective and inference}\label{sec3_training}

The network is trained with joint real-space and reciprocal-space supervision. The real-space term constrains valid localized Hamiltonian matrix elements, whereas the reciprocal-space terms constrain low-energy, high-energy and cross-subspace blocks in the reference generalized-eigenvector basis. The losses on the projected $PP$, $QQ$, and $PQ$ Hamiltonian blocks [Eq.~\eqref{eq:appendix-projected-blocks}] penalize off-diagonal errors both within and between the two subspaces. These errors can mix the reference states and change the interband matrix elements that enter the response functions. A scalar energy-gauge shift is eliminated analytically for every supervised sample. The training objective and evaluation metric are defined in Appendices~\ref{app:training-objective} and~\ref{app:evaluation-metric}, respectively. All architecture, data, optimization and software settings are reported separately in Appendix~\ref{app:implementation-details}.

\subsection{Electronic-structure and response evaluation}\label{sec3_evaluation}
We used ABACUS code~\citep{lipengfei_2016} to compute the DFT reference Hamiltonians and overlap matrices for the electronic-structure and response comparisons reported here. Electronic band structures are obtained by solving the generalized eigenvalue problem with the DFT overlap matrix and either the DFT or predicted real-space Hamiltonian, referencing each spectrum to its own Fermi level or occupied-count valence-band maximum (VBM). Rashba splittings are extracted from directional scans around $\Gamma$ along the path maximizing the DFT splitting, while intrinsic spin Hall conductivity, Berry curvature, second-harmonic generation (SHG), and shift-current responses are computed with PYATB \cite{jin2023pyatb} using identical structures, overlap matrices, Brillouin-zone samplings, and broadening parameters for DFT and model Hamiltonians within each comparison. Predicted real-space Hamiltonians are Hermitized prior to downstream calculations, without inversion averaging or a posteriori symmetry projection. 
For the SHG calculations, we modify PYATB to apply the non-Abelian
connection convention consistently throughout each $PT$-degenerate
subspace, eliminating dependence on the arbitrary choice of basis
within degenerate subspaces while leaving nondegenerate matrix
elements unchanged. In the centrosymmetric 2H bilayer WSe$_2$
ablation, the comparison model removes the parity constraint from
the $SO(2)$ interaction. The DFT reference and both models are
evaluated using the same modified PYATB implementation and
identical computational settings.
Further computational details and the residuals of the symmetry-forbidden optical responses are given in Appendix~\ref{app:implementation-response}.

\section*{Code Availability}

\section*{Data Availability}

\section*{Conflict of Interest Statement}
The authors declare no conflicts of interest.

\section*{Acknowledgements}
This work was supported by the Advanced Materials–National Science and Technology Major Project (Grant No. 2025ZD0618401), the National Natural Science Foundation of China (Grant No. 62506112), the Operating Funds of the Institute of Artificial Intelligence, Hefei Comprehensive National Science Center (Grant No. 22KT004), and the Innovation Program for Quantum Science and Technology (Grant No. 2021ZD0301200). Numerical calculations were performed using the high-performance computing facilities at the University of Science and Technology of China (USTC) and the Hefei Advanced Computing Center.

\appendix

\section{Theoretical derivation and proofs}\label{app:theory-proof}

\subsection{$O(3)$ irreducible representations and the directional tensor product}\label{app:theory-o3}

For an $O(3)$ irrep $(l,p)$, rotations act through the $(2l+1)$-dimensional Wigner representation $D^{(l)}(G)$ and inversion $I=-I_3$ acts as multiplication by $p\in\{+1,-1\}$. Because inversion is central in three dimensions, every $g\in O(3)$ can be written as either $G$ or $IG$ with $G\in SO(3)$. We define the parity type
\begin{equation}
	s=p(-1)^l.
	\label{eq:proof-parity-type}
\end{equation}
Natural-parity channels have $s=+1$, namely $0e,1o,2e,\ldots$, whereas unnatural-parity channels have $s=-1$, namely $0o,1e,2o,\ldots$.

Consider the coupling of input, directional, and output angular channels. Suppressing channel multiplicities, the standard directional $SO(3)$ tensor product is
\begin{equation}
	z_{m_o}^{(l_o)}
	=\sum_{l_i,l_f}\sum_{m_i,m_f}
	C^{l_om_o}_{l_im_i,l_fm_f}
	x_{m_i}^{(l_i)}Y_{l_fm_f}(\widehat{\mathbf r})
	h_{l_il_fl_o}(\eta),
	\label{eq:proof-so3-tensor-product}
\end{equation}
where $\eta$ denotes any collection of invariant scalar edge variables. In NextHAM-V2, $\eta$ may include the scalar context $\mathbf c_{ab}$; because $\eta$ is invariant, allowing $h$ to depend on it does not alter any group transformation below. The CG coefficient is nonzero only when
\begin{equation}
	|l_i-l_f|\le l_o\le l_i+l_f,
	\qquad
	m_o=m_i+m_f.
	\label{eq:proof-cg-selection}
\end{equation}
Equation~\eqref{eq:proof-so3-tensor-product} is an intertwiner by construction.

\subsection{Edge alignment and elimination of the directional magnetic sum}\label{app:theory-alignment}

For a non-onsite edge with $\mathbf r\ne0$, define
	$\widehat{\mathbf r}=\mathbf r/\lVert\mathbf r\rVert$ and select any
	$R_{\widehat{\mathbf r}}\in SO(3)$ satisfying
\begin{equation}
	R_{\widehat{\mathbf r}}\widehat{\mathbf r}=\widehat{\mathbf z}.
\end{equation}
The aligned input is $\widetilde{\mathbf x}^{(l_i)}=D^{(l_i)}(R_{\widehat{\mathbf r}})\mathbf x^{(l_i)}$. Spherical-harmonic covariance gives
\begin{equation}
	Y_{l_fm_f}(R_{\widehat{\mathbf r}}\widehat{\mathbf r})
	=Y_{l_fm_f}(\widehat{\mathbf z})
	=z_{l_f}\delta_{m_f0}.
\end{equation}
Absorbing the constant $z_{l_f}$ into $h_{l_il_fl_o}$ reduces Eq.~\eqref{eq:proof-so3-tensor-product} in the aligned frame to
\begin{equation}
	\widetilde z_{m_o}^{(l_o)}
	=\sum_{l_i,l_f}\sum_{m_i}
	C^{l_om_o}_{l_im_i,l_f0}
	\widetilde x_{m_i}^{(l_i)}h_{l_il_fl_o}(\eta).
	\label{eq:proof-aligned-tensor-product}
\end{equation}
The magnetic selection rule now gives $m_o=m_i$. Thus, for fixed $(l_i,l_o)$, the aligned tensor product cannot mix different absolute magnetic orders; it acts independently on $m=0$ and each pair $(m,-m)$.

The frame $R_{\widehat{\mathbf r}}$ is not unique. If $\widetilde R_{\widehat{\mathbf r}}$ is another valid choice, then
\begin{equation}
	\widetilde R_{\widehat{\mathbf r}}=Q R_{\widehat{\mathbf r}},
	\qquad Q\widehat{\mathbf z}=\widehat{\mathbf z},
	\qquad Q\in SO(2)_z.
	\label{eq:proof-frame-gauge}
\end{equation}
This residual frame freedom is the stabilizer of the aligned edge direction.

\subsection{Complex-to-real basis transformation of the aligned CG blocks}\label{app:theory-real-basis}

The network uses real spherical harmonics, whereas the simplest CG sign identity is stated in the complex Condon--Shortley basis. Let $\mathbf u^{(l)}$ and $\mathbf x^{(l)}$ denote the complex- and real-basis components, respectively, with
\begin{equation}
	\mathbf u^{(l)}=Q^{(l)}\mathbf x^{(l)}.
\end{equation}
For $m>0$, order both bases as $(m,-m)$ and use
\begin{equation}
	Q_l^{(m)}=
	\frac{(-i)^l}{\sqrt2}
	\begin{pmatrix}
		\epsilon_m&i\epsilon_m\\
		1&-i
	\end{pmatrix},
	\qquad
	\epsilon_m=(-1)^m,
	\label{eq:proof-real-change}
\end{equation}
while $Q_l^{(0)}=(-i)^l$. Direct multiplication verifies $(Q^{(l)})^\dagger Q^{(l)}=I$. The global phase $(-i)^l$ is chosen so that the transformed CG tensors are real.

Let the complex-basis CG coefficient be denoted by $\mathsf C$. Under the real Condon--Shortley phase convention,
\begin{equation}
	\mathsf C^{l_o,-m_o}_{l_i,-m_i,l_f,-m_f}
	=(-1)^{l_i+l_f+l_o}
	\mathsf C^{l_om_o}_{l_im_i,l_fm_f}.
	\label{eq:proof-cg-sign}
\end{equation}
Set
\begin{equation}
	S=l_i+l_f+l_o,
	\qquad
	c_{\pm m}=\mathsf C^{l_o,\pm m}_{l_i,\pm m,l_f0}.
\end{equation}
Equation~\eqref{eq:proof-cg-sign} gives
\begin{equation}
	c_{-m}=(-1)^S c_m.
	\label{eq:proof-c-sign}
\end{equation}
Let $\nu_{l_il_fl_o}>0$ denote the normalization factor for the adopted real CG convention. In the complex $(m,-m)$ subspace, the aligned block is diagonal,
\begin{equation}
	\boldsymbol{\mathsf C}^{(c)}_m=
	\begin{pmatrix}c_m&0\\0&c_{-m}\end{pmatrix}.
\end{equation}
The corresponding real-basis block is
\begin{align}
	\mathbf C_m^{l_il_fl_o}
	&=\nu_{l_il_fl_o}Q_{l_f}^{(0)}
	\left(Q_{l_o}^{(m)}\right)^\dagger
	\boldsymbol{\mathsf C}^{(c)}_mQ_{l_i}^{(m)}\\
	&=\frac{\nu_{l_il_fl_o}\gamma_S}{2}
	\begin{pmatrix}
		c_m+c_{-m}&i(c_m-c_{-m})\\
		-i(c_m-c_{-m})&c_m+c_{-m}
	\end{pmatrix},
	\label{eq:proof-real-cg-change}
\end{align}
where
\begin{equation}
	\gamma_S=(-1)^{l_o}(-i)^S.
\end{equation}
Substituting Eq.~\eqref{eq:proof-c-sign} into Eq.~\eqref{eq:proof-real-cg-change} gives
\begin{equation}
	\mathbf C_m^{l_il_fl_o}=
	\begin{cases}
		a_m^{l_il_fl_o}I_2,&S\ \text{even},\\[4pt]
		b_m^{l_il_fl_o}J,&S\ \text{odd},
	\end{cases}
	\qquad
	J=\begin{pmatrix}0&-1\\1&0\end{pmatrix},
	\label{eq:proof-real-cg-block}
\end{equation}
with
\begin{align}
	a_m^{l_il_fl_o}
	&=\nu_{l_il_fl_o}\gamma_Sc_m,
	&&S\ \text{even},\\
	b_m^{l_il_fl_o}
	&=-i\nu_{l_il_fl_o}\gamma_Sc_m,
	&&S\ \text{odd}.
\end{align}
When $S$ is even, $\gamma_S$ is real; when $S$ is odd, $-i\gamma_S$ is real. Therefore both $a_m$ and $b_m$ are real. For $m=0$,
\begin{equation}
	C^{l_o0}_{l_i0,l_f0}=\nu_{l_il_fl_o}\gamma_Sc_0,
	\qquad
	c_0=(-1)^Sc_0,
\end{equation}
so the aligned $m=0$ coefficient vanishes for odd $S$.

\begin{lemma}[Structure of every aligned real CG block]
	\label{lem:cg-block}
	For $m>0$, an aligned real CG path is proportional to $I_2$ when $l_i+l_f+l_o$ is even and proportional to $J$ when it is odd. For $m=0$, every odd-$S$ path vanishes.
\end{lemma}
\begin{proof}
	The statement follows directly from Eqs.~\eqref{eq:proof-cg-sign}--\eqref{eq:proof-real-cg-block}.
\end{proof}

\subsection{Exact SO(2) reparameterization and its invertibility}\label{app:theory-reparameterization}

For fixed $(l_i,l_o)$, the triangle rule permits
\begin{equation}
	\mathcal L(l_i,l_o)
	=\left\{l_f:|l_i-l_o|\le l_f\le l_i+l_o\right\}.
\end{equation}
Let $M=\min(l_i,l_o)$. Then
\begin{equation}
	|\mathcal L(l_i,l_o)|=2M+1,
\end{equation}
which equals the number of signed magnetic indices $m=-M,-M+1,\ldots,M$.

Using Lemma~\ref{lem:cg-block}, define the reparameterized coefficients for $m>0$ by
\begin{align}
	\widetilde h_m^{l_i,l_o}(\eta)
	&=\sum_{\substack{l_f\in\mathcal L(l_i,l_o)\\S\ \mathrm{even}}}
	a_m^{l_il_fl_o}h_{l_il_fl_o}(\eta),\\
	\widetilde h_{-m}^{l_i,l_o}(\eta)
	&=\sum_{\substack{l_f\in\mathcal L(l_i,l_o)\\S\ \mathrm{odd}}}
	b_m^{l_il_fl_o}h_{l_il_fl_o}(\eta),
	\label{eq:proof-reparam-positive-negative}
\end{align}
and
\begin{equation}
	\widetilde h_0^{l_i,l_o}(\eta)
	=\sum_{\substack{l_f\in\mathcal L(l_i,l_o)\\S\ \mathrm{even}}}
	C^{l_o0}_{l_i0,l_f0}h_{l_il_fl_o}(\eta).
	\label{eq:proof-reparam-zero}
\end{equation}
The aligned action is then
\begin{equation}
	\begin{pmatrix}w_m\\w_{-m}\end{pmatrix}
	=
	\begin{pmatrix}
		\widetilde h_m&-\widetilde h_{-m}\\
		\widetilde h_{-m}&\widetilde h_m
	\end{pmatrix}
	\begin{pmatrix}\widetilde x_m\\\widetilde x_{-m}\end{pmatrix},
	\qquad m>0,
	\label{eq:proof-reparam-block}
\end{equation}
and $w_0=\widetilde h_0\widetilde x_0$.

\begin{proposition}[Bijectivity of the path reparameterization]
	\label{prop:reparam-bijection}
	For every fixed $(l_i,l_o)$, the linear map
	\begin{equation}
		\{h_{l_il_fl_o}\}_{l_f\in\mathcal L(l_i,l_o)}
		\longleftrightarrow
		\{\widetilde h_m^{l_i,l_o}\}_{m=-M}^{M}
	\end{equation}
	is bijective.
\end{proposition}
\begin{proof}
	The domain and codomain both have dimension $2M+1$, so it is sufficient to prove injectivity. Suppose every reparameterized coefficient is zero. By Eqs.~\eqref{eq:proof-reparam-positive-negative} and \eqref{eq:proof-reparam-zero}, the complete aligned linear operator is then zero:
	\begin{equation}
		\sum_{l_f\in\mathcal L(l_i,l_o)}
		h_{l_il_fl_o}\mathbf C^{l_il_fl_o}=0,
		\label{eq:proof-zero-linear-combination}
	\end{equation}
	where $\mathbf C^{l_il_fl_o}$ denotes the fixed-$m_f=0$ CG matrix over all $m_i$ and $m_o$. The CG orthogonality relation for these matrices is
	\begin{equation}
		\left\langle
		\mathbf C^{l_il_f'l_o},\mathbf C^{l_il_fl_o}
		\right\rangle_F
		=\kappa_{l_f}\delta_{l_f'l_f},
		\qquad \kappa_{l_f}>0.
		\label{eq:proof-cg-orthogonality}
	\end{equation}
	Taking the Frobenius inner product of Eq.~\eqref{eq:proof-zero-linear-combination} with $\mathbf C^{l_il_f'l_o}$ gives
	\begin{equation}
		0=\kappa_{l_f'}h_{l_il_f'l_o}.
	\end{equation}
	Since $\kappa_{l_f'}>0$, every original path coefficient vanishes. Hence the map is injective and, by equal finite dimensions, bijective.
\end{proof}

Proposition~\ref{prop:reparam-bijection} establishes that the $SO(2)$ coefficients form an equivalent coordinate system for the aligned linear operator. With channel multiplicities, each scalar coefficient is promoted to a matrix between multiplicity spaces; the argument applies independently to every input--output channel pair.

\subsection{The SO(2) commutant and local-frame gauge independence}\label{app:theory-commutant}

In the real basis, a rotation by $\varphi$ around the aligned $z$ axis acts on the $(m,-m)$ pair as
\begin{equation}
	C^{(m)}(\varphi)=
	\begin{pmatrix}
		\cos(m\varphi)&-\sin(m\varphi)\\
		\sin(m\varphi)&\cos(m\varphi)
	\end{pmatrix}.
	\label{eq:proof-so2-representation}
\end{equation}

\begin{lemma}[Complete real commutant of a nonzero magnetic block]
	\label{lem:so2-commutant}
	A real $2\times2$ matrix $K$ commutes with $C^{(m)}(\varphi)$ for every $\varphi$ and fixed $m>0$ if and only if
	\begin{equation}
		K=aI_2+bJ
		=\begin{pmatrix}a&-b\\b&a\end{pmatrix}
	\end{equation}
	for real $a$ and $b$.
\end{lemma}
\begin{proof}
	Write $K=\begin{pmatrix}u&v\\w&t\end{pmatrix}$. Commutation for all $\varphi$ is equivalent to commutation with the generator $J=\left.\frac{1}{m}\frac{d}{d\varphi}C^{(m)}(\varphi)\right|_{\varphi=0}$. The equality $KJ=JK$ gives $t=u$ and $v=-w$. Therefore $K=uI_2+wJ$. Conversely, both $I_2$ and $J$ commute with every polynomial in $J$, and $C^{(m)}(\varphi)=\cos(m\varphi)I_2+\sin(m\varphi)J$, so every matrix of this form commutes with all $C^{(m)}(\varphi)$.
\end{proof}

With channel multiplicities, $a$ and $b$ become arbitrary real matrices $A$ and $B$ between input and output channel spaces, yielding exactly Eq.~\eqref{eq:appendix-so2-channel-block}. For $m=0$, the residual representation is trivial, so any channel map is allowed.

\begin{lemma}[Independence of the edge-frame gauge]
	\label{lem:frame-independence}
	Let $\mathcal K$ be the direct sum of the $m=0$ maps and the blocks in Lemma~\ref{lem:so2-commutant}. Then
	\begin{equation}
		\mathcal F(\mathbf x,\widehat{\mathbf r})
		=D_o(R_{\widehat{\mathbf r}}^{-1})\mathcal K
		D_i(R_{\widehat{\mathbf r}})\mathbf x
		\label{eq:proof-full-local-operator}
	\end{equation}
	is independent of the particular valid choice of $R_{\widehat{\mathbf r}}$.
\end{lemma}
\begin{proof}
	Let $\widetilde R_{\widehat{\mathbf r}}=QR_{\widehat{\mathbf r}}$ be another valid frame, with $Q\in SO(2)_z$ as in Eq.~\eqref{eq:proof-frame-gauge}. The blockwise commutation relation is more generally the intertwining relation
	\begin{equation}
		\mathcal K D_i(Q)=D_o(Q)\mathcal K.
	\end{equation}
	Using this relation,
	\begin{align}
		D_o(\widetilde R_{\widehat{\mathbf r}}^{-1})\mathcal K
		D_i(\widetilde R_{\widehat{\mathbf r}})
		&=D_o(R_{\widehat{\mathbf r}}^{-1})D_o(Q^{-1})
		\mathcal K D_i(Q)D_i(R_{\widehat{\mathbf r}})\\
		&=D_o(R_{\widehat{\mathbf r}}^{-1})\mathcal K
		D_i(R_{\widehat{\mathbf r}}).
	\end{align}
	Thus the global operator does not depend on the arbitrary azimuthal orientation of the local frame.
\end{proof}

\subsection{Recovery of global $SO(3)$ equivariance}\label{app:theory-so3-recovery}

\begin{proposition}[Global rotational equivariance]
	\label{prop:global-so3}
	The operator in Eq.~\eqref{eq:proof-full-local-operator} satisfies
	\begin{equation}
		\mathcal F\!\left(D_i(G)\mathbf x,G\widehat{\mathbf r}\right)
		=D_o(G)\mathcal F(\mathbf x,\widehat{\mathbf r})
	\end{equation}
	for every $G\in SO(3)$.
\end{proposition}
\begin{proof}
	Both $R_{G\widehat{\mathbf r}}G$ and $R_{\widehat{\mathbf r}}$ map $\widehat{\mathbf r}$ to $\widehat{\mathbf z}$. Hence
	\begin{equation}
		R_{G\widehat{\mathbf r}}G
		=Q_{\widehat{\mathbf r}}(G)R_{\widehat{\mathbf r}},
		\qquad Q_{\widehat{\mathbf r}}(G)\in SO(2)_z.
		\label{eq:proof-global-frame-relation}
	\end{equation}
	Using Eq.~\eqref{eq:proof-global-frame-relation} and the local intertwining relation,
	\begin{align}
		\mathcal F\!\left(D_i(G)\mathbf x,G\widehat{\mathbf r}\right)
		&=D_o(R_{G\widehat{\mathbf r}}^{-1})\mathcal K
		D_i(R_{G\widehat{\mathbf r}})D_i(G)\mathbf x\\
		&=D_o(G)D_o(R_{\widehat{\mathbf r}}^{-1})
		D_o(Q^{-1})\mathcal K D_i(Q)
		D_i(R_{\widehat{\mathbf r}})\mathbf x\\
		&=D_o(G)D_o(R_{\widehat{\mathbf r}}^{-1})\mathcal K
		D_i(R_{\widehat{\mathbf r}})\mathbf x\\
		&=D_o(G)\mathcal F(\mathbf x,\widehat{\mathbf r}).
	\end{align}
	This proves global $SO(3)$ equivariance.
\end{proof}

\subsection{Inversion, parity selection and exact $O(3)$ equivariance}\label{app:theory-parity}

An ordinary spherical harmonic of degree $l_f$ has parity
\begin{equation}
	Y_{l_fm_f}(-\widehat{\mathbf r})
	=(-1)^{l_f}Y_{l_fm_f}(\widehat{\mathbf r}),
\end{equation}
so its $O(3)$ parity is $p_f=(-1)^{l_f}$ and its parity type is $s_f=p_f(-1)^{l_f}=+1$. An $O(3)$ tensor product can contain an output $(l_o,p_o)$ only when
\begin{equation}
	p_o=p_ip_f=p_i(-1)^{l_f}.
	\label{eq:proof-parity-conservation}
\end{equation}
Substituting $p_i=s_i(-1)^{l_i}$ and $p_o=s_o(-1)^{l_o}$ into Eq.~\eqref{eq:proof-parity-conservation} yields
\begin{equation}
	s_o=s_i(-1)^{l_i+l_f+l_o}=s_i(-1)^S.
	\label{eq:proof-parity-selection}
\end{equation}
Therefore $S$ is even when $s_o=s_i$ and odd when $s_o=-s_i$. Lemma~\ref{lem:cg-block} then implies the exact masks
\begin{align}
	s_o=s_i:
	&\quad \widetilde h_{-m}=0,\qquad m>0,\\
	s_o=-s_i:
	&\quad \widetilde h_m=0\quad (m>0),
	\qquad \widetilde h_0=0.
	\label{eq:proof-parity-mask}
\end{align}
These are precisely the masks in Eq.~\eqref{eq:appendix-parity-masks}.

\begin{proposition}[Inversion equivariance]
	\label{prop:inversion}
	The reparameterized operator with Eq.~\eqref{eq:proof-parity-mask} satisfies
	\begin{equation}
		\mathcal F\!\left(D_i(I)\mathbf x,I\widehat{\mathbf r}\right)
		=D_o(I)\mathcal F(\mathbf x,\widehat{\mathbf r}).
	\end{equation}
\end{proposition}
\begin{proof}
	By Proposition~\ref{prop:reparam-bijection}, the SO(2) operator is exactly the same linear map as the sum of the retained CG paths in Eq.~\eqref{eq:proof-so3-tensor-product}. It is therefore sufficient to check each retained path. Under inversion, the input contributes $p_i$ and the directional harmonic contributes $(-1)^{l_f}=p_f$. For every retained path, Eq.~\eqref{eq:proof-parity-conservation} gives
	\begin{equation}
		p_i(-1)^{l_f}=p_ip_f=p_o.
	\end{equation}
	Thus each path transforms with the output parity $p_o$, and so does their sum. The masks remove exactly the paths for which this equality would fail. Hence the reparameterized operator is inversion equivariant.
\end{proof}

\begin{corollary}[Exact $O(3)$ equivariance]
	\label{cor:o3-equivariance}
	The parity-preserving SO(2) operator is $O(3)$ equivariant.
\end{corollary}
\begin{proof}
	Proposition~\ref{prop:global-so3} covers every proper rotation and Proposition~\ref{prop:inversion} covers inversion. Since every $g\in O(3)$ is either $G$ or $IG$ for a proper rotation $G$, and inversion commutes with rotations, the equivariance relation follows for all of $O(3)$.
\end{proof}

The hidden representation in Eq.~\eqref{eq:implementation-hidden-irreps} has $s=+1$ for every channel. Consequently, hidden-to-hidden SO(2) convolutions retain only the $A$ component in Eq.~\eqref{eq:appendix-so2-channel-block}. The second convolution of the fourth block maps the same natural-parity input to both parity types in Eq.~\eqref{eq:implementation-output-irreps}: natural-parity outputs use the $A$ component, and unnatural-parity outputs use the $B$ component with zero $m=0$ entry.

\subsection{Closure of the complete NextHAM-V2 network}\label{app:theory-network-closure}

\begin{proposition}[Network-level $E(3)$ equivariance]
	\label{prop:network-e3}
	Assume the input zeroth-step Hamiltonian obeys the orbital-basis covariance law $H^{(0)}\mapsto D^\dagger(g)H^{(0)}D(g)$. Then the complete mapping
	\begin{equation}
		(\mathcal G,H^{(0)})\longmapsto\widehat H
	\end{equation}
	implemented by NextHAM-V2 is exactly $E(3)$ equivariant.
\end{proposition}
\begin{proof}
	The result follows from the equivariance of the constituent maps and closure under composition and direct sums.
	
	First, $\mathcal D_{\mathrm{WE}}$ and $\mathcal R_{\mathrm{WE}}$ are intertwiners between orbital matrix blocks and their irreducible tensors. Therefore the initial node and edge features in Eqs.~\eqref{eq:appendix-h0-edge-encoding} and \eqref{eq:appendix-h0-node-encoding} transform in their declared $O(3)$ representations.
	
	Second, relative periodic edge vectors are unchanged by a uniform translation and rotate or invert with the structure. Distances and Gaussian radial features are invariant. The query, key, edge context and head weights depend only on $0e$ channels and distances, so Eqs.~\eqref{eq:appendix-query-key}--\eqref{eq:appendix-attention-weights} produce invariant scalars.
	
	Third, every non-onsite value convolution is $O(3)$ equivariant by Corollary~\ref{cor:o3-equivariance}. The onsite branch is an equivariant linear map. Equivariant normalization, invariant scalar gating, channel-wise multiplication by invariant functions, direct sums and equivariant linear maps all preserve the declared transformation law.
	
	Fourth, multiplying an equivariant value by an invariant scalar leaves its representation unchanged. Summation over incoming neighbours is permutation invariant and equivariant. The residual node and edge additions combine tensors of the same representation, so Eqs.~\eqref{eq:appendix-node-edge-update} preserve equivariance block by block. Induction over the four interaction blocks therefore gives an equivariant final edge tensor $\mathbf e_{ab}^{(4)}$.
	
	Fifth, the output linear map and Wigner--Eckart reconstruction transform the predicted correction according to the orbital-matrix covariance law. Adding the covariant prior $H^{(0)}$ preserves the same law. Hence the entire network is $O(3)$ equivariant. Because all geometric inputs are relative and periodic, a uniform translation leaves the computed tensors unchanged. Combining translation invariance with $O(3)$ equivariance gives exact $E(3)$ equivariance.
\end{proof}

\subsection{Angular complexity}\label{app:theory-complexity}

Let $n_l^{\mathrm{in}}$ and $n_l^{\mathrm{out}}$ be the input and output multiplicities at angular order $l$, and let $\mathcal P$ be the retained set of tensor-product paths. A direct dense tensor-product implementation has the upper-bound operation count
\begin{equation}
	N_{\mathrm{TP}}
	\lesssim
	\sum_{(l_i,l_f,l_o)\in\mathcal P}
	n_{l_i}^{\mathrm{in}}n_{l_o}^{\mathrm{out}}
	(2l_i+1)(2l_f+1)(2l_o+1).
	\label{eq:proof-tp-complexity}
\end{equation}
For dense angular orders up to $L$ and fixed multiplicities, there are $\mathcal O(L^3)$ admissible angular triples and each dimensional product is at most $\mathcal O(L^3)$, giving the upper bound $\mathcal O(L^6)$.

The reparameterized operation iterates over $(l_i,l_o,m)$ and performs dense channel maps in multiplicity space,
\begin{equation}
	N_{\mathrm{SO(2)}}
	\lesssim
	\sum_{l_i,l_o=0}^{L}
	n_{l_i}^{\mathrm{in}}n_{l_o}^{\mathrm{out}}
	\left[2\min(l_i,l_o)+1\right].
	\label{eq:proof-so2-complexity}
\end{equation}
With fixed multiplicities, the double angular sum contributes $\mathcal O(L^2)$ pairs and the magnetic factor contributes at most $\mathcal O(L)$, so Eq.~\eqref{eq:proof-so2-complexity} is $\mathcal O(L^3)$. Rotating a direct sum of irreps into or out of an edge frame costs
\begin{equation}
	N_{\mathrm{rot}}
	\lesssim\sum_{l=0}^{L}n_l(2l+1)^2,
	\label{eq:proof-rotation-complexity}
\end{equation}
which is also $\mathcal O(L^3)$ for fixed multiplicities. The parity masks set one of the two parameter families to zero for each parity-type mapping and do not increase either upper bound. Actual cost depends on the retained paths, channel multiplicities and implementation details, but the dense angular-order scaling is reduced from $\mathcal O(L^6)$ to $\mathcal O(L^3)$.

\begin{proof}[Proof of Theorem~\ref{thm:exact-e3}]
	Proposition~\ref{prop:reparam-bijection} establishes a bijection between the $SO(2)$ parameters and the symmetry-allowed CG paths. Corollary~\ref{cor:o3-equivariance} proves that the parity-constrained local operator is exactly $O(3)$ equivariant. Proposition~\ref{prop:network-e3} extends this result to the complete network and includes translations, establishing $E(3)$ equivariance. Equations~\eqref{eq:proof-tp-complexity}--\eqref{eq:proof-rotation-complexity} give the stated dense angular-complexity bounds. These results together prove every claim in Theorem~\ref{thm:exact-e3}.
\end{proof}

\section{Neural network architecture}\label{app:network-details}

\subsection{Hamiltonian representation and periodic graph notation}\label{app:hamiltonian-representation}

Let $i$ denote an orbital centre in the reference unit cell and let $j$ denote an orbital centre translated by a lattice vector $\mathbf R$. In a localized atomic-orbital basis, the real-space Hamiltonian block is
\begin{equation}
	H_{ij}^{\alpha\beta}(\mathbf R)
	=\left\langle\phi_i^\alpha(0)\middle|\hat H\middle|\phi_j^\beta(\mathbf R)\right\rangle,
	\label{eq:app-real-hamiltonian}
\end{equation}
where $\alpha$ and $\beta$ index local orbitals and, when present, their spin components. If $\boldsymbol\tau_i$ and $\boldsymbol\tau_j$ are the positions of the two centers inside the cell, the directed periodic edge vector and its length are
\begin{equation}
	\mathbf r_{ab}=\mathbf R+\boldsymbol\tau_j-\boldsymbol\tau_i,
	\qquad
	r_{ab}=\lVert\mathbf r_{ab}\rVert,
	\qquad
	\widehat{\mathbf r}_{ab}=\mathbf r_{ab}/r_{ab}.
	\label{eq:app-edge-vector}
\end{equation}
Here $a=(i,0)$ and $b=(j,\mathbf R)$ are used as compact indices. Onsite blocks satisfy $a=b$ and $r_{aa}=0$; non-onsite edges are included when their periodic distance is within the cutoff specified in Appendix~\ref{app:implementation-details}.

In the cell-periodic Bloch convention used by the training objective,
\begin{equation}
	H(\mathbf k)=\sum_{\mathbf R}H(\mathbf R)e^{i\mathbf k\cdot\mathbf R},
	\qquad
	S(\mathbf k)=\sum_{\mathbf R}S(\mathbf R)e^{i\mathbf k\cdot\mathbf R},
	\label{eq:appendix-bloch-transform}
\end{equation}
and the generalized eigenproblem is
\begin{equation}
	H(\mathbf k)C_{n\mathbf k}=E_{n\mathbf k}S(\mathbf k)C_{n\mathbf k}.
	\label{eq:app-generalized-eigenproblem}
\end{equation}
A convention that also includes the orbital-centre phase uses
\begin{equation}
	\widetilde H_{ij}^{\alpha\beta}(\mathbf k)
	=\sum_{\mathbf R}H_{ij}^{\alpha\beta}(\mathbf R)
	e^{i\mathbf k\cdot(\mathbf R+\boldsymbol\tau_j-\boldsymbol\tau_i)}.
\end{equation}
Defining $V_{i\alpha,j\beta}(\mathbf k)=\delta_{ij}\delta_{\alpha\beta}e^{i\mathbf k\cdot\boldsymbol\tau_i}$ gives
\begin{equation}
	\widetilde H(\mathbf k)=V^\dagger(\mathbf k)H(\mathbf k)V(\mathbf k),
	\qquad
	\widetilde S(\mathbf k)=V^\dagger(\mathbf k)S(\mathbf k)V(\mathbf k),
\end{equation}
so the two conventions are unitarily equivalent and have identical generalized eigenvalues.

\subsection{Zeroth-step Hamiltonian encoding}\label{app:input-encoding}

The periodic graph is supplied together with a zeroth-step Hamiltonian $H^{(0)}$ in exactly the same local basis as the target Hamiltonian. For each directed orbital block, the Wigner--Eckart decomposition $\mathcal D_{\mathrm{WE}}$ converts the matrix representation into a direct sum of $O(3)$ irreducible tensors. An equivariant linear projection then gives the fixed initial edge descriptor,
\begin{align}
	\mathbf t_{ab}^{(0)}
	&=\mathcal D_{\mathrm{WE}}\!\left(H_{ab}^{(0)}\right),\\
	\mathbf e_{ab}^{(0)}
	&=\mathcal L_{\mathrm{in}}\mathbf t_{ab}^{(0)}.
	\label{eq:appendix-h0-edge-encoding}
\end{align}
The decomposition and reconstruction maps are intertwiners between the orbital-matrix action $H\mapsto D^\dagger(g)HD(g)$ and the corresponding direct sum of irreducible tensor actions. Thus, a symmetry transformation of $H^{(0)}$ produces the same transformation of $\mathbf t^{(0)}$ and $\mathbf e^{(0)}$.

Initial node representations are obtained from onsite blocks,
\begin{equation}
	\mathbf x_a^{(0)}
	=\sum_{(a,a)\in\mathcal E_{aa}}\mathbf e_{aa}^{(0)}.
	\label{eq:appendix-h0-node-encoding}
\end{equation}
This construction introduces atomic identity and the preliminary local electronic environment through the Hamiltonian itself rather than through a separate learnable element embedding.

Every edge length is expanded in a Gaussian radial basis,
\begin{equation}
	g_{ab,k}=\exp\!\left[-\frac{(r_{ab}-d_k)^2}{2\sigma^2}\right],
	\qquad k=1,\ldots,64,
	\label{eq:appendix-radial-basis}
\end{equation}
with $d_k$ and $\sigma$ given in Appendix~\ref{app:implementation-details}. The direction $\widehat{\mathbf r}_{ab}$ is not concatenated to a scalar feature vector; it is used only to construct the Wigner rotations in the equivariant value path.

\subsection{Representation convention and equivariant normalization}\label{app:representation-convention}

A feature space is written as a direct sum
\begin{equation}
	\mathcal V=\bigoplus_{l,p}n_{l,p}V_{l,p},
\end{equation}
where $V_{l,p}$ is the $(2l+1)$-dimensional real $O(3)$ irrep of angular order $l$ and parity $p\in\{+1,-1\}$, and $n_{l,p}$ is its channel multiplicity. For a rotation $G$, every copy transforms with the real Wigner matrix $D^{(l)}(G)$; inversion multiplies the copy by $p$. Equivariant linear maps mix channel copies only within compatible irreducible types and act identically on all magnetic components of a copy.

$\operatorname{EqLN}$ denotes the equivariant normalization used before each interaction and inside the first value convolution. It rescales and shifts invariant scalar channels and rescales each nonscalar irrep using statistics that are invariant under the orthogonal action; it does not mix magnetic components in a manner that depends on the coordinate frame. Therefore,
\begin{equation}
	\operatorname{EqLN}\!\left(D(g)\mathbf x\right)
	=D(g)\operatorname{EqLN}(\mathbf x).
\end{equation}
At interaction block $n$, the node and fixed edge descriptors are pre-normalized as
\begin{equation}
	\bar{\mathbf x}_a^{(n)}=\operatorname{EqLN}\!\left(\mathbf x_a^{(n)}\right),
	\qquad
	\bar{\mathbf e}_{ab}^{(0)}=\operatorname{EqLN}\!\left(\mathbf e_{ab}^{(0)}\right).
	\label{eq:appendix-pre-normalization}
\end{equation}

\subsection{Invariant edge context and head weights}\label{app:scalar-attention}

Only the invariant $0e$ channels of the endpoint nodes are used to generate the scalar query and key vectors. For four heads,
\begin{align}
	\operatorname{vec}_{h}\!\left(\mathbf q_b^{(h)}\right)
	&=\operatorname{MLP}_q\!\left(\Pi_{0e}\bar{\mathbf x}_b^{(n)}\right),\\
	\operatorname{vec}_{h}\!\left(\mathbf k_a^{(h)}\right)
	&=\operatorname{MLP}_k\!\left(\Pi_{0e}\bar{\mathbf x}_a^{(n)}\right),
	\label{eq:appendix-query-key}
\end{align}
where $\Pi_{0e}$ selects invariant even scalars and $\operatorname{vec}_{h}$ concatenates the head outputs. The scalar edge context is
\begin{align}
	\mathbf c_{ab}
	=\operatorname{MLP}_{e}\!\left[
	\operatorname{vec}_{h}\!\left(
	\mathbf q_b^{(h)},\mathbf k_a^{(h)},
	\frac{\mathbf q_b^{(h)}\odot\mathbf k_a^{(h)}}{\sqrt{d_q}},
	\mathbf q_b^{(h)}-\mathbf k_a^{(h)}
	\right),\mathbf g_{ab}\right],
	\label{eq:appendix-edge-context}
\end{align}
and the four pairwise head weights are
\begin{equation}
	\boldsymbol\alpha_{ab}=\operatorname{MLP}_{\alpha}(\mathbf c_{ab})\in\mathbb R^4.
	\label{eq:appendix-attention-weights}
\end{equation}
Here $d_q=16$ in the reported model. Because all inputs to Eqs.~\eqref{eq:appendix-query-key}--\eqref{eq:appendix-attention-weights} are invariant scalars, both $\mathbf c_{ab}$ and $\boldsymbol\alpha_{ab}$ are invariant under $O(3)$. The four weights are generated independently for each edge and are not softmax-normalized over the incoming neighbourhood.

\subsection{Parity-preserving SO(2) convolution}\label{app:so2-computation}

The input to the equivariant value path combines the two endpoint nodes with the fixed zeroth-step edge descriptor,
\begin{equation}
	\mathbf m_{ab}^{(n)}
	=\mathcal L_{\mathrm{pre}}\!\left[
	\bar{\mathbf x}_a^{(n)}\oplus
	\bar{\mathbf x}_b^{(n)}\oplus
	\bar{\mathbf e}_{ab}^{(0)}\right].
	\label{eq:appendix-value-input}
\end{equation}
A non-onsite $SO(2)$ convolution is defined as follows.

For every directed edge with $r_{ab}>0$, choose a rotation $R_{ab}\in SO(3)$ satisfying
\begin{equation}
	R_{ab}\widehat{\mathbf r}_{ab}=\widehat{\mathbf z}.
	\label{eq:appendix-frame-alignment}
\end{equation}
For an input irrep $(l_i,p_i)$ with multiplicity $n_i$, rotate all channel copies into the edge frame,
\begin{equation}
	\widetilde{\mathbf u}^{(l_i,p_i)}
	=\left(I_{n_i}\otimes D^{(l_i)}(R_{ab})\right)
	\mathbf u^{(l_i,p_i)}.
	\label{eq:appendix-rotate-in}
\end{equation}
For each magnetic order $m$, let $\widetilde{\mathbf u}_{m}^{(l_i,p_i)}\in\mathbb R^{n_i}$ denote the vector over channel multiplicities. For every input--output pair $(l_i,p_i)\rightarrow(l_o,p_o)$ and every $m=1,\ldots,\min(l_i,l_o)$, the learned invariant context $\mathbf c_{ab}$ generates two real channel maps
\begin{equation}
	A_{ab,m}^{i\rightarrow o}=A_m^{i\rightarrow o}(\mathbf c_{ab})\in\mathbb R^{n_o\times n_i},
	\qquad
	B_{ab,m}^{i\rightarrow o}=B_m^{i\rightarrow o}(\mathbf c_{ab})\in\mathbb R^{n_o\times n_i}.
\end{equation}
Their action on the real $(m,-m)$ pair is
\begin{equation}
	\begin{pmatrix}
		\mathbf w_{m}^{i\rightarrow o}\\
		\mathbf w_{-m}^{i\rightarrow o}
	\end{pmatrix}
	=
	\begin{pmatrix}
		A_{ab,m}^{i\rightarrow o}&-B_{ab,m}^{i\rightarrow o}\\
		B_{ab,m}^{i\rightarrow o}&A_{ab,m}^{i\rightarrow o}
	\end{pmatrix}
	\begin{pmatrix}
		\widetilde{\mathbf u}_{m}^{(l_i,p_i)}\\
		\widetilde{\mathbf u}_{-m}^{(l_i,p_i)}
	\end{pmatrix}.
	\label{eq:appendix-so2-channel-block}
\end{equation}
For $m=0$, the block is one-dimensional in magnetic space,
\begin{equation}
	\mathbf w_{0}^{i\rightarrow o}
	=A_{ab,0}^{i\rightarrow o}\widetilde{\mathbf u}_{0}^{(l_i,p_i)}.
	\label{eq:appendix-so2-mzero}
\end{equation}
Define the parity type of a channel by $s=p(-1)^l$. The parameter masks are
\begin{align}
	s_o=s_i:
	&\quad B_{ab,m}^{i\rightarrow o}=0,\qquad m>0,\\
	s_o=-s_i:
	&\quad A_{ab,m}^{i\rightarrow o}=0\quad (m>0),
	\qquad A_{ab,0}^{i\rightarrow o}=0.
	\label{eq:appendix-parity-masks}
\end{align}
Thus a same-parity-type mapping uses the component proportional to $I_2$ in the $SO(2)$ commutant, whereas an opposite-parity-type mapping uses its antisymmetric component and has no $m=0$ contribution.

The contributions from all input irreps are summed at fixed output irrep and magnetic order,
\begin{equation}
	\widetilde{\mathbf z}_{m}^{(l_o,p_o)}
	=\sum_{(l_i,p_i)}\mathbf w_{m}^{i\rightarrow o},
\end{equation}
and the output is rotated back to the global frame,
\begin{equation}
	\mathbf z^{(l_o,p_o)}
	=\left(I_{n_o}\otimes D^{(l_o)}(R_{ab}^{-1})\right)
	\widetilde{\mathbf z}^{(l_o,p_o)}.
	\label{eq:appendix-rotate-out}
\end{equation}
Equations~\eqref{eq:appendix-frame-alignment}--\eqref{eq:appendix-rotate-out} jointly define $\operatorname{SO2Conv}(\mathbf u;\widehat{\mathbf r}_{ab},\mathbf c_{ab})$. Local-frame gauge independence, the bijective reparameterization of CG paths, and $O(3)$ equivariance are established in Appendix~\ref{app:theory-proof}.

The value branch uses two such convolutions. Writing $\mathcal C_1^{(n)}$ and $\mathcal C_2^{(n)}$ for the two operators, its non-onsite computation is
\begin{align}
	\mathbf u_{ab}^{(n)}
	&=\mathcal C_1^{(n)}\!\left(
	\mathbf m_{ab}^{(n)};\widehat{\mathbf r}_{ab},\mathbf c_{ab}\right),\\
	\mathbf u_{ab}^{\prime(n)}
	&=\operatorname{EqLN}\!\left[
	\boldsymbol\rho^{(n)}(\mathbf c_{ab})\odot
	\operatorname{Gate}\!\left(\mathbf u_{ab}^{(n)}\right)
	\right],\\
	\mathbf v_{ab}^{(n)}
	&=\mathcal C_2^{(n)}\!\left(
	\mathbf u_{ab}^{\prime(n)};\widehat{\mathbf r}_{ab},\mathbf c_{ab}\right).
	\label{eq:appendix-double-so2}
\end{align}
$\operatorname{Gate}$ is an equivariant gated nonlinearity in which invariant scalar gates modulate complete nonscalar irreps, and $\boldsymbol\rho^{(n)}(\mathbf c_{ab})$ is an invariant channel-wise modulation. The first convolution therefore performs angular and channel mixing followed by gated nonlinear processing, distance-aware modulation and equivariant normalization. The second convolution is linear in the equivariant input and maps it to four value heads.

For onsite blocks, $\widehat{\mathbf r}_{aa}$ is undefined. Their value branch is therefore evaluated without a local frame,
\begin{equation}
	\mathbf v_{aa}^{(n)}=\mathcal L_{\mathrm{onsite}}^{(n)}\mathbf m_{aa}^{(n)},
	\label{eq:appendix-onsite-map}
\end{equation}
where $\mathcal L_{\mathrm{onsite}}^{(n)}$ is an $O(3)$-equivariant linear map with the same required output representation as the non-onsite value branch.

\subsection{Node aggregation, edge retention and block recursion}\label{app:transformer-block}

The output $\mathbf v_{ab}^{(n)}$ is split into four heads and multiplied by the corresponding entries of $\boldsymbol\alpha_{ab}$. Scalar multiplication is broadcast over every component of the associated irreducible tensors. The node and edge outputs of block $n$ are
\begin{align}
	\mathbf x_b^{(n+1)}
	&=\mathcal L_{\mathrm{node}}^{(n)}\!\left(
	\sum_{a:(a,b)\in\mathcal E}
	\boldsymbol\alpha_{ab}\odot\mathbf v_{ab}^{(n)}
	\right)
	+\mathcal L_{\mathrm{node,skip}}^{(n)}\mathbf x_b^{(n)},\\
	\mathbf e_{ab}^{(n+1)}
	&=\mathcal L_{\mathrm{edge}}^{(n)}\!\left(
	\boldsymbol\alpha_{ab}\odot\mathbf v_{ab}^{(n)}
	\right)
	+\mathcal L_{\mathrm{edge,skip}}^{(n)}\mathbf e_{ab}^{(0)}.
	\label{eq:appendix-node-edge-update}
\end{align}
The neighbour sum is permutation invariant and preserves equivariance because it adds tensors of the same representation. For $n=0,1,2$, $\mathbf x^{(n+1)}$ becomes the node input to the next block. In every block, the edge input to Eq.~\eqref{eq:appendix-value-input} remains the fixed $\mathbf e^{(0)}$ obtained from $H^{(0)}$; the intermediate $\mathbf e^{(1)}$, $\mathbf e^{(2)}$ and $\mathbf e^{(3)}$ are not recursively fed into the next block. The fourth block, $n=3$, produces the pair-resolved representation $\mathbf e_{ab}^{(4)}$ used by the output head.

Equations~\eqref{eq:appendix-pre-normalization}--\eqref{eq:appendix-node-edge-update} specify one complete interaction block. Applying them for $n=0,1,2,3$, together with the initialization in Eqs.~\eqref{eq:appendix-h0-edge-encoding} and \eqref{eq:appendix-h0-node-encoding}, defines the full message-passing calculation.

\subsection{Output representation and Hamiltonian reconstruction}\label{app:output-parameterization}

The final edge representation is projected to the irreducible content required by products of orbitals in the $4s2p2d1f$ basis and reconstructed into a matrix block,
\begin{equation}
	\Delta\widehat H_{ab}
	=\mathcal R_{\mathrm{WE}}\!\left(
	\mathcal L_{\mathrm{out}}\mathbf e_{ab}^{(4)}\right).
	\label{eq:appendix-output-reconstruction}
\end{equation}
The reported output head learns only the real-valued same-spin correction and applies the same correction to the two diagonal spin blocks. With spin labels $\uparrow$ and $\downarrow$,
\begin{align}
	\operatorname{Re}\Delta\widehat H_{ab}^{\uparrow\uparrow}
	&=\operatorname{Re}\Delta\widehat H_{ab}^{\downarrow\downarrow}
	=\Delta\widehat H_{ab}^{\mathrm{net}},\\
	\operatorname{Im}\Delta\widehat H_{ab}^{\uparrow\uparrow}
	&=\operatorname{Im}\Delta\widehat H_{ab}^{\downarrow\downarrow}=0,\\
	\Delta\widehat H_{ab}^{\uparrow\downarrow}
	&=\Delta\widehat H_{ab}^{\downarrow\uparrow}=0.
	\label{eq:appendix-spin-output}
\end{align}
For the correction components fixed to zero above, the final Hamiltonian retains the corresponding values from $H^{(0)}$. The complete prediction is
\begin{equation}
	\widehat H_{ab}=H_{ab}^{(0)}+\Delta\widehat H_{ab}.
\end{equation}

\subsection{Joint real- and reciprocal-space training objective}\label{app:training-objective}

The training objective combines direct supervision of localized Hamiltonian blocks with a projected reciprocal-space objective \citep{yin2026advancing}. Let $\mathcal M_{R,\alpha\beta}$ be the mask of valid real-space matrix elements and let $N_R=\sum_{\mathbf R,\alpha,\beta}\mathcal M_{R,\alpha\beta}$. The arbitrary global energy zero is represented by a real scalar $\mu$ through
\begin{equation}
	H_{\mathrm{gt}}(\mathbf R,\mu)
	=H_{\mathrm{gt}}(\mathbf R)+\mu S(\mathbf R).
\end{equation}
The real-space mean-squared error is
\begin{equation}
	\mathcal L_H^{(R)}(\mu)=
	\frac{1}{N_R}\sum_{\mathbf R,\alpha,\beta}
	\mathcal M_{R,\alpha\beta}
	\left|\widehat H_{\alpha\beta}(\mathbf R)
	-H_{\mathrm{gt},\alpha\beta}(\mathbf R)
	-\mu S_{\alpha\beta}(\mathbf R)\right|^2.
	\label{eq:appendix-real-loss}
\end{equation}
The absolute square includes both real and imaginary parts, and masked entries do not contribute to either the numerator or the normalization.

At a supervised $\mathbf k$ point, the reference generalized eigenvectors are normalized by
\begin{equation}
	U^\dagger(\mathbf k)S(\mathbf k)U(\mathbf k)=I
\end{equation}
and partitioned as $U(\mathbf k)=[P(\mathbf k),Q(\mathbf k)]$. $P$ contains states no more than $10\,\mathrm{eV}$ above the Fermi level, and $Q$ contains the remaining states. For any reciprocal-space Hamiltonian,
\begin{equation}
	\widetilde H_{PP}=P^\dagger HP,
	\qquad
	\widetilde H_{QQ}=Q^\dagger HQ,
	\qquad
	\widetilde H_{PQ}=P^\dagger HQ.
	\label{eq:appendix-projected-blocks}
\end{equation}
The corresponding losses are
\begin{align}
	\mathcal L_P^{(k)}(\mu)
	&=\frac{1}{N_P}
	\left\|\widetilde{\widehat H}_{PP}
	-\widetilde H_{\mathrm{gt},PP}-\mu I_P\right\|_F^2,\\
	\mathcal L_Q^{(k)}(\mu)
	&=\frac{1}{N_Q}
	\left\|\widetilde{\widehat H}_{QQ}
	-\widetilde H_{\mathrm{gt},QQ}-\mu I_Q\right\|_F^2,\\
	\mathcal L_{PQ}^{(k)}
	&=\frac{1}{N_{PQ}}
	\left\|\widetilde{\widehat H}_{PQ}
	-\widetilde H_{\mathrm{gt},PQ}\right\|_F^2.
	\label{eq:appendix-k-losses}
\end{align}
Here $d_P$ and $d_Q$ denote the numbers of states spanning the $P$ and $Q$
subspaces, respectively, and $N_P=d_P^2$, $N_Q=d_Q^2$, and $N_{PQ}=d_Pd_Q$.
The $PQ$ block is independent of $\mu$ because $P^\dagger SQ=0$ under the generalized orthonormality condition. The total objective is
\begin{equation}
	\mathcal L_{\mathrm{all}}=
	0.955\,\mathcal L_H^{(R)}
	+0.020\,\mathcal L_P^{(k)}
	+0.010\,\mathcal L_Q^{(k)}
	+0.015\,\mathcal L_{PQ}^{(k)}.
	\label{eq:appendix-total-loss}
\end{equation}

The optimal gauge shift can be obtained analytically. Define $\Delta_R=\widehat H-H_{\mathrm{gt}}$ and let $\Delta_P$ and $\Delta_Q$ denote the corresponding $PP$ and $QQ$ differences. Introduce normalized complex inner products consistent with the loss normalizations,
\begin{align}
	\langle A,B\rangle_R
	&=\frac{1}{N_R}\sum_{\mathbf R,\alpha,\beta}
	\mathcal M_{R,\alpha\beta}A_{\alpha\beta}^*(\mathbf R)B_{\alpha\beta}(\mathbf R),\\
	\langle A,B\rangle_P
	&=\frac{1}{N_P}\operatorname{Tr}(A^\dagger B),
	\qquad
	\langle A,B\rangle_Q
	=\frac{1}{N_Q}\operatorname{Tr}(A^\dagger B).
\end{align}
With $f_R=0.955$, $f_P=0.020$ and $f_Q=0.010$, the gauge-dependent part is
\begin{align}
	\mathcal L_\mu
	={}&f_R\langle\Delta_R-\mu S,\Delta_R-\mu S\rangle_R\\
	&+f_P\langle\Delta_P-\mu I_P,\Delta_P-\mu I_P\rangle_P\\
	&+f_Q\langle\Delta_Q-\mu I_Q,\Delta_Q-\mu I_Q\rangle_Q.
\end{align}
Because $\mu$ is real, expansion gives
\begin{equation}
	\mathcal L_\mu
	=\mathrm{const}-2\mu\mathcal N+\mu^2\mathcal D,
\end{equation}
where
\begin{align}
	\mathcal N={}&
	f_R\operatorname{Re}\langle\Delta_R,S\rangle_R
	+f_P\operatorname{Re}\langle\Delta_P,I_P\rangle_P
	+f_Q\operatorname{Re}\langle\Delta_Q,I_Q\rangle_Q,\\
	\mathcal D={}&
	f_R\langle S,S\rangle_R
	+f_P\langle I_P,I_P\rangle_P
	+f_Q\langle I_Q,I_Q\rangle_Q.
\end{align}
For nonempty supervision, $\mathcal D>0$. Therefore $\partial\mathcal L_\mu/\partial\mu=0$ has the unique solution
\begin{equation}
	\mu^\star=
	\frac{
		f_R\operatorname{Re}\langle\Delta_R,S\rangle_R
		+f_P\operatorname{Re}\langle\Delta_P,I_P\rangle_P
		+f_Q\operatorname{Re}\langle\Delta_Q,I_Q\rangle_Q
	}{
		f_R\langle S,S\rangle_R
		+f_P\langle I_P,I_P\rangle_P
		+f_Q\langle I_Q,I_Q\rangle_Q
	}.
	\label{eq:appendix-optimal-gauge}
\end{equation}
If only real-space supervision is available, Eq.~\eqref{eq:appendix-optimal-gauge} reduces to
\begin{equation}
	\mu^\star=
	\frac{\operatorname{Re}\langle\widehat H-H_{\mathrm{gt}},S\rangle_R}
	{\langle S,S\rangle_R}.
\end{equation}
For a sample containing reference eigenvectors, one $\mathbf k$ point is drawn uniformly from its stored discrete set at each training draw, and all three projected blocks are evaluated at that point. Samples containing only real-space matrices are trained with $\mathcal L_H^{(R)}$ alone.

\subsection{Evaluation and electronic-structure reconstruction}\label{app:evaluation-metric}

Following NextHAM-V1~\citep{yin2026advancing}, we determine a global energy shift $\mu_{\mathrm{eval}}$ for each structure by least-squares fitting over all real-space Hamiltonian blocks,
\begin{equation}
 \mu_{\mathrm{eval}} =
 \frac{\operatorname{Re}\sum_{\mathbf R,\alpha,\beta}
 [\widehat H_{\alpha\beta}(\mathbf R)-H_{\mathrm{gt},\alpha\beta}(\mathbf R)]
 S_{\alpha\beta}^{*}(\mathbf R)}
 {\sum_{\mathbf R,\alpha,\beta}|S_{\alpha\beta}(\mathbf R)|^2+10^{-6}} .
 \label{eq:evaluation-shift}
\end{equation}
We apply the same shift to all four spin blocks. The Gauge MAE is the mean absolute value of the complex residuals over all valid matrix elements,
\begin{equation}
	\operatorname{GaugeMAE}=
	\frac{1}{N_R+10^{-7}}\sum_{\mathbf R,\alpha,\beta}
	\mathcal M_{R,\alpha\beta}
	\left|\widehat H_{\alpha\beta}(\mathbf R)
	-H_{\mathrm{gt},\alpha\beta}(\mathbf R)
	-\mu_{\mathrm{eval}} S_{\alpha\beta}(\mathbf R)\right|.
	\label{eq:appendix-gauge-mae}
\end{equation}
We determine the shift separately for each baseline and report the arithmetic mean of the Gauge MAE over all structures in the test set.

At inference, Eqs.~\eqref{eq:appendix-h0-edge-encoding}--\eqref{eq:appendix-output-reconstruction} produce the real-space blocks $\widehat H(\mathbf R)$. Reciprocal-space matrices are then assembled by Eq.~\eqref{eq:appendix-bloch-transform}, and the electronic eigenvalues and eigenvectors are obtained from Eq.~\eqref{eq:app-generalized-eigenproblem} using the corresponding overlap matrix.

\subsection{Spin- and element-resolved Hamiltonian errors}\label{app:hamiltonian-benchmark}

NextHAM-V1 and NextHAM-V2 are evaluated on the same $3{,}000$-structure test list
using identical validity masks, per-structure gauge fitting, complex-modulus error,
and structure-level averaging. Table~\ref{vis_H_table} gives the real and
imaginary errors for each of the four spin blocks. The output head learns only
a real-valued same-spin correction. The remaining components are inherited from
$H^{(0)}$ [Eq.~\eqref{eq:appendix-spin-output}].

For each element in Fig.~\ref{fig:element-mae}, we average the structure-level Gauge MAE over all test structures containing that element. A structure contributes once to each of its constituent elements, so the subsets overlap.

\section{Computational and training details}\label{app:implementation-details}

\subsection{Graph, radial basis and orbital representation}\label{app:implementation-graph}

Periodic graphs are constructed with an $8.0\,\text{\AA}$ interaction cutoff. Each edge length is expanded using 64 Gaussian functions with centers uniformly distributed over $[0,10]$~\text{\AA} and width $\sigma=5/64$~\text{\AA}. Hamiltonian blocks use a $4s2p2d1f$ localized-orbital basis. This corresponds to 27 orbitals per spin channel and 54 basis functions per atom when both spin components are included. The orbital-product representation used by the output contains angular channels up to $l=7$.

\subsection{Network dimensions}\label{app:implementation-network}

The network contains four interaction blocks and four value heads. The node representation and each value head in the first three blocks use
\begin{equation}
	\mathcal V_{\mathrm h}
	=128(0e)\oplus64(1o)\oplus32(2e)\oplus32(3o)
	\oplus32(4e)\oplus32(5o)\oplus16(6e)\oplus8(7o).
	\label{eq:implementation-hidden-irreps}
\end{equation}
Every channel in $\mathcal V_{\mathrm h}$ has natural parity, $s=p(-1)^l=+1$. In the fourth block, each value head uses
\begin{align}
	\mathcal V_{\mathrm{head}}={}&
	64(0e)\oplus32(0o)\oplus32(1e)\oplus32(1o)
	\oplus16(2e)\oplus16(2o)\nonumber\\
	&\oplus16(3e)\oplus16(3o)\oplus16(4e)\oplus16(4o)
	\oplus16(5e)\oplus16(5o)\nonumber\\
	&\oplus8(6e)\oplus8(6o)\oplus4(7e)\oplus4(7o),
	\label{eq:implementation-output-irreps}
\end{align}
which contains both parity types required by the orbital-product output.

For comparison, the hidden representation in the first three interaction
blocks of NextHAM-V1 is
\begin{equation}
	\mathcal V_{\mathrm h}^{\mathrm{NextHAM\text{-}V1}}
	=32(0e)\oplus16(1o)\oplus16(1e)\oplus8(2e)\oplus8(2o)
	\oplus8(3e)\oplus8(3o)\oplus8(4e).
	\label{eq:implementation-nextham-hidden-irreps}
\end{equation}
For a representation $\mathcal V=\bigoplus_{l,p}n_{lp}(lp)$, the irrep
multiplicity is $N_{\mathrm{irrep}}=\sum_{l,p}n_{lp}$ and the expanded
component dimension is $D=\sum_{l,p}n_{lp}(2l+1)$. These definitions give
$(N_{\mathrm{irrep}},D)=(104,392)$ for NextHAM-V1 and $(344,1672)$ for
NextHAM-V2, a 4.27-fold increase in expanded component dimension. The comparison refers to the internal hidden representations in
the first three interaction blocks; the output representations are determined
separately by the orbital-product basis.

Each query and key has dimension 16 per head. The query and key MLPs have hidden width 64. The scalar edge-fusion network has widths $320\rightarrow128\rightarrow128\rightarrow64$, and the edge-weight network has widths $64\rightarrow64\rightarrow64\rightarrow4$. Their hidden layers use LayerNorm and SiLU. The four edge weights are generated independently for each atomic pair and are not softmax-normalized across neighboring edges.

The output head predicts the real-valued same-spin correction and applies it identically to the two diagonal spin blocks. The imaginary same-spin correction and both spin-off-diagonal corrections are fixed to zero, as stated in Eq.~\eqref{eq:appendix-spin-output}; the corresponding final Hamiltonian components are inherited from $H^{(0)}$.

\subsection{Training and validation data}\label{app:implementation-data}

For the Hamiltonian accuracy benchmark, we use the original Materials-HAM-SOC split of 12,000 training, 2,000 validation, and 3,000 test structures, as in NextHAM-V1~\citep{yin2026advancing}.

For bulk electronic properties, we combine the original 12,000 training structures with 53,210 additional structures from the Materials Project. The expanded dataset comprises 65,210 training structures and 4,799 validation structures. Reference Bloch eigenstates are available for the original 12,000 training structures.

For two-dimensional materials, we construct a dataset from the Computational 2D Materials Database (C2DB)~\citep{haastrup2018c2db}. It comprises 10,618 training structures and 2,657 validation structures. Of the training structures, 3,000 have reference Bloch eigenstates.

For all three datasets, we compute reference Hamiltonians for non-magnetic crystals with spin--orbit coupling using ABACUS~\citep{lipengfei_2016} in the orbital basis described above. As detailed in Appendix~\ref{app:training-objective}, we apply joint real- and reciprocal-space supervision to structures with reference Bloch eigenstates and real-space supervision alone to the remaining structures.

Every preprocessed sample contains the periodic edge vectors, source and target indices, element information, the original and irreducibly decomposed zeroth-step Hamiltonian, the reference correction $\Delta H_{\mathrm{gt}}=H_{\mathrm{gt}}-H^{(0)}$, the overlap matrix and the valid-matrix-element mask. Samples used for reciprocal-space supervision additionally contain the lattice matrix, atomic coordinates, the stored $\mathbf k$ points, reference generalized eigenvectors and the indices defining the $P/Q$ partition. Training and validation samples are read from fixed lists and partitioned across devices by a distributed sampler.

\subsection{Optimization and distributed training}\label{app:implementation-training}

For both the original and expanded Materials-HAM-SOC datasets, the standard training protocol uses PyTorch DistributedDataParallel on four NVIDIA A800 GPUs, each with 80~GiB of memory. The local batch size is one structure per GPU and the global batch size is four. The schedule spans 30 epochs with the Adam optimizer, $\beta_1=0.9$, $\beta_2=0.999$, $\epsilon=10^{-8}$, and zero weight decay. The learning rate follows cosine decay from $3\times10^{-4}$ to $10^{-6}$ without warmup and is updated after each optimization step. The random seed is fixed to 42 for training and inference. Training samples are reshuffled at each epoch, the validation order is fixed, and gradients are synchronized at each parameter update. We save a checkpoint after each epoch and select the one with the best validation performance for testing.

For two-dimensional materials, we initialize the network with pretrained Hamiltonian model weights and continue training on the C2DB-derived dataset.

The implementation uses PyTorch~2.2.0, E3NN~0.5.6 and CUDA~12.1.

\subsection{Electronic-structure and response calculation settings}\label{app:implementation-response}

For the four BaZrSe$_3$ slabs in Fig.~\ref{fig:soc-strain-generalization}(c--g), we sample 161 points along each of 12 paths through $\Gamma$, with in-plane directions spaced by $15^\circ$ from $0^\circ$ to $165^\circ$ in fractional reciprocal coordinates. Each path extends 0.06 in fractional coordinates on either side of $\Gamma$. We define the Rashba splitting along each path as the maximum energy separation between the 79th and 80th bands. The DFT splitting is largest along $90^\circ$ for all four structures. We use this direction and the same band pair for both calculations.

For the intrinsic spin Hall conductivity in Fig.~\ref{fig:quantum-responses}(a--c), we use a $100\times100\times100$ mesh and a broadening of $0.05$~eV for fcc Pt. For bulk 2H MoSe$_2$ and WSe$_2$, we use the lattice parameters of Ref.~\citep{zhu2011giant}, a $48\times48\times8$ mesh, a broadening of $0.02$~eV, and an energy step of $0.01$~eV.

For monolayer Ga$_2$SSe in Fig.~\ref{fig:quantum-responses}(d--f), we evaluate the occupied-state Berry curvature on a $120\times120\times1$ mesh and the shift-current conductivity $\sigma^{yxx}$ on a $1000\times1000\times1$ mesh with Gaussian broadening of $0.05$~eV.

For the centrosymmetric 2H bilayer WSe$_2$ ablation, the inversion-equivariant and unconstrained checkpoints are trained independently and evaluated on the same structure using the same inference precision and identical post-processing settings.  SHG is computed in the length gauge on a $768\times768\times1$ grid over $0.05$--$0.95\,\mathrm{eV}$ with a $0.05\,\mathrm{eV}$ step and broadening. Shift current is computed on a $1000\times1000\times1$ grid over $0.01$--$4.00\,\mathrm{eV}$ with a $0.01\,\mathrm{eV}$ step, $0.05\,\mathrm{eV}$ broadening, Gaussian smearing, and 52 occupied bands. The global residual is defined as the root mean square over all sampled photon energies and tensor components, with no symmetry projection applied to either the predicted responses or the DFT reference.

All SHG calculations for the DFT reference and both models are performed using the same modified PYATB implementation \cite{jin2023pyatb}, with a consistent gauge treatment of $PT$-degenerate subspaces. No inversion symmetrization is applied to the input matrices or response tensors.

The global SHG RMS residuals for the DFT reference and the inversion-equivariant model are $4.99\times10^{-9}$ and $9.25\times10^{-9}\,\mathrm{nm/V}$, respectively, whereas the residual for the unconstrained model reaches $1.01\times10^{-4}\,\mathrm{nm/V}$. Similarly, the shift-current residuals for the DFT reference and the inversion-equivariant model are both on the order of $10^{-7}\,\mu\mathrm{A/V^2}$, whereas the residual for the unconstrained model reaches about $3.64\times10^{-2}\,\mu\mathrm{A/V^2}$.

\bibliography{sn_bibliography}

\end{document}